\documentclass[11pt,a4paper]{article}
\usepackage[margin=27mm,top=25mm,bottom=28mm]{geometry}
\usepackage[T1]{fontenc}
\usepackage{lmodern,amsmath,amssymb,amsthm,mathtools}
\usepackage{microtype,booktabs,tabularx,graphicx,enumitem,xcolor,tikz}
\usetikzlibrary{arrows.meta,positioning,calc,decorations.pathreplacing,fit,backgrounds}
\definecolor{navy}{HTML}{183B53}
\definecolor{jade}{HTML}{006858}
\definecolor{rust}{HTML}{AD421D}
\usepackage[unicode,colorlinks=true,linkcolor=navy,citecolor=jade,urlcolor=jade,bookmarksnumbered=true]{hyperref}
\setlist{itemsep=2pt,topsep=5pt}
\allowdisplaybreaks[2]
\numberwithin{equation}{section}
\newtheorem{theorem}{Theorem}[section]
\newtheorem{corollary}[theorem]{Corollary}
\newtheorem{proposition}[theorem]{Proposition}
\newtheorem{lemma}[theorem]{Lemma}
\theoremstyle{definition}
\newtheorem{definition}[theorem]{Definition}
\theoremstyle{remark}
\newtheorem{remark}[theorem]{Remark}
\newcommand{\F}{\mathbb F}

\newcommand{\Z}{\mathbb Z}
\newcommand{\E}{\mathbb E}

\newcommand{\ind}{\mathbf 1}
\newcommand{\SL}{\mathrm{SL}}
\newcommand{\rk}{\operatorname{rank}}
\newcommand{\aff}{\mathrm{aff}}
\newcommand{\CH}{C_{\mathrm H}}
\newcommand{\Dhist}{D_{\mathrm H}}
\newcommand{\Ca}{C_{\aff}}
\newcommand{\Da}{D_{\aff}}
\newcommand{\lean}[1]{\texttt{\detokenize{#1}}}
\newcommand{\papertitle}{An Omega(sqrt(log k)) to O(log k) Gap Between the Cut Bound and Network Coding Capacity in Undirected Multiple-Unicast Networks}
\hypersetup{pdftitle={\papertitle},pdfauthor={Charles Cao},pdfkeywords={network coding, multiple unicast, undirected networks, sparsest cut, entropy, Lean 4}}
\begin{document}
\begin{center}
{\LARGE\bfseries An $\Omega(\sqrt{\log k})$ to $O(\log k)$ Gap Between the Cut Bound\\[3pt]
and Network Coding Capacity in Undirected\\[3pt]Multiple-Unicast Networks\par}
\medskip
{\large Charles Cao\par}
\smallskip
{\normalsize University of Tennessee, Knoxville\par}
{\small\href{mailto:cao@utk.edu}{\texttt{cao@utk.edu}}\par}
\end{center}
\begin{abstract}
How much can the sparsest cut overestimate the zero-error coding capacity of an undirected multiple-unicast network?
For every $k\ge16$, we construct a simple connected network of maximum degree three with $k$ sessions, $2k$ distinct terminal leaves, and cut bound $\Phi=1$, yet common zero-error capacity $O(1/\sqrt{\log k})$.
The worst-case cut-to-capacity ratio $D(k)$ is therefore unbounded, satisfying $\Omega(\sqrt{\log k})\le D(k)\le O(\log k)$ (and $\Omega(\sqrt{\log n})$ in the number of vertices $n$).
The bound holds for arbitrary nonlinear codes, finite alphabets, and unlimited memory under a fixed schedule, and persists under directional transcript-entropy charges and a full-history Shannon relaxation.

We also separate restricted classes and clarify the barrier for Shannon-type bounds.
On a separate family indexed by $m\ge1$, the full-history Shannon relaxation admits constant rate at least $1/36$, while every binary vector-affine code has rate at most $48000/m$.
For vector-affine codes, the worst-case gap is $\Theta(\log k)$ in any fixed prime characteristic (or finite set of primes), and at least $(\log k)^{1-o(1)}$ even when each code chooses its own finite field after seeing the network.
For unrestricted codes, a tight $\Theta(\log k)$ gap follows from either of two unproved hypotheses: a uniform spectral distance realization on edge and demand pairs, or a field without bounded-degree regular port expanders.
Under the variable-count Weak \#ETH, results in recent preprints imply the second hypothesis and hence $D(k)=\Theta(\log k)$; this step is not part of our formalization.
All other results, including the unconditional bounds and both conditional implications, are proved end to end in Lean~4 using only the three standard axioms.
\end{abstract}

\section{Introduction}\label{sec:intro}

Suppose that every cut of an undirected network has at least one unit of capacity for each message whose endpoints it separates.
Can intermediate nodes deliver all $k$ messages simultaneously at some positive constant rate, independent of $k$, if they are allowed to code arbitrarily?
We prove that the answer is no.
For every $k\ge16$, there exists a simple connected network of maximum degree three with $k$ independent unicast sessions, $2k$ distinct terminal leaves, and unit cut bound in which every zero-error code has common rate $O(1/\sqrt{\log k})$.

\paragraph{Two different gaps.}
Let $R$ be the maximum common fractional routing rate, $C$ the zero-error coding capacity, and $\Phi$ the cut bound.
Because $R\le C\le\Phi$, the classical flow--cut ratio factors as
\[
 \frac{\Phi}{R}=\frac{\Phi}{C}\,\frac{C}{R}.
\]
The two factors ask different questions.
The undirected multiple-unicast conjecture of Li and Li~\cite{lili} concerned the second factor $C/R$.
Zhang, Li, and Li~\cite{zll} and Braverman and He~\cite{bh} disproved it, and an amplification theorem of Braverman, Garg, and Schvartzman~\cite{bgs} then implied an unbounded coding advantage.
Cao~\cite{cao} showed that the worst-case value of $C/R$ is $\Theta(\log k)$, achieved by instances on which a linear code attains the cut bound exactly ($\Phi=C$).
Thus the entire logarithmic flow--cut gap can sit in the second factor.

This paper settles the qualitative question for the first factor $\Phi/C$.
Let $D(k)=\sup\Phi/C$ over all admissible networks with $k$ sessions.
Even for arbitrary nonlinear codes, finite alphabets, and unlimited memory under a fixed schedule, $D(k)$ is unbounded:
\[
 \underbrace{\frac{\sqrt{\log k}}{62304}\ \le\ D(k)}_{\text{Theorem~\ref{thm:main}}}
 \ \le\ \underbrace{\vphantom{\frac{\sqrt{\log k}}{62304}}\frac{80}{\log 2}\log k}_{\text{flow--cut bound}}
 \qquad(k\ge16).
\]
Whether the unconditional order of $D(k)$ is $\Theta(\log k)$ or $o(\log k)$ remains open.

\begin{figure}[tbp]
\centering
\includegraphics[width=\linewidth]{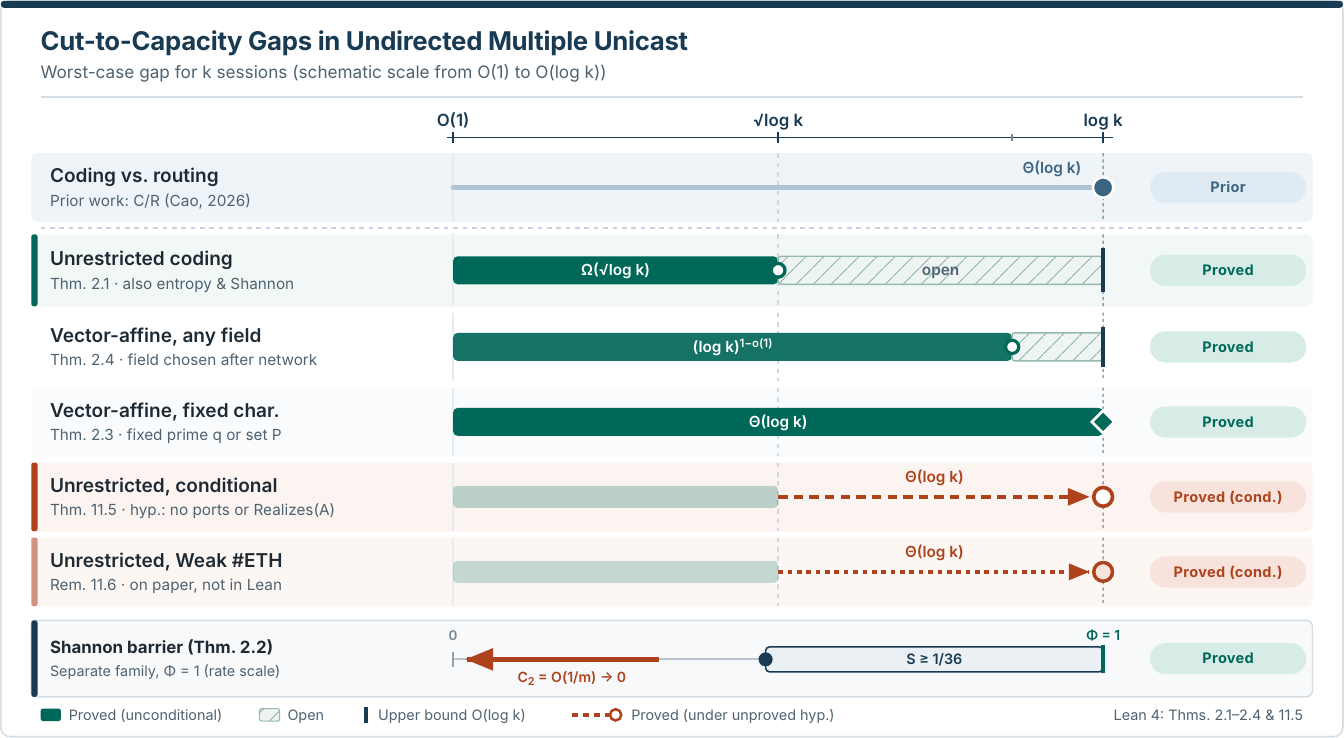}
\caption{\textbf{Overview of main results.} The upper rows compare the worst-case coding-to-routing gap $C/R$ from prior work~\cite{cao} with the worst-case cut-to-capacity gaps $\Phi/F(k)$ established here across unrestricted codes, entropy charges, the full-history Shannon relaxation, and vector-affine codes. Dashed lines mark conditional implications: Theorem~\ref{thm:conditional} assumes either ``some field has no ports'' (Definition~\ref{def:conditional-ports}) or $\operatorname{Realizes}(A)$ (Definition~\ref{def:conditional-realizes}), and combining it with Proposition~2.2 of~\cite{dongfan} gives the Weak~\#ETH row (on paper, not formalized in Lean~4). The bottom row summarizes the Shannon barrier on the separate Cayley family $N(2,m,4000)$. All horizontal scales are schematic.}
\label{fig:results}
\end{figure}

\paragraph{Main contributions.}
Figure~\ref{fig:results} summarizes our results, which separate into four parts stated precisely in Section~\ref{sec:model} and Section~\ref{sec:conditional}.
\begin{itemize}
 \item \emph{Unbounded cut-to-capacity gap for unrestricted codes (Theorem~\ref{thm:main}).}
 For every $k\ge16$, we give a simple connected network of maximum degree three with $k$ sessions, $2k$ distinct terminal leaves, $k\le n\le k^{16}$ vertices, and $\Phi=1$ on which $\Phi/C\ge\sqrt{\log k}/62304\ge\sqrt{\log n}/249216$.
 The same network gives the same lower bound for directional transcript-entropy capacity $\CH$ and for a full-history Shannon relaxation $S$.
 Consequently, each of $D(k)$, $\Dhist(k)$, and $D_S(k)$ lies between $\sqrt{\log k}/62304$ and $(80/\log 2)\log k$ for all $k\ge16$.

 \item \emph{A barrier for the full-history Shannon relaxation (Theorem~\ref{thm:shannon}).}
 On a separate network family with $\Phi=1$ indexed by $m\ge1$, the full-history Shannon relaxation admits constant rate $S\ge1/36$, whereas every binary vector-affine code has rate $C_2\le48000/m$.
 This shows that the Shannon relaxation alone cannot establish vanishing rates on these networks, though it does not separate $S$ from unrestricted capacity $C$.

 \item \emph{Logarithmic and near-logarithmic gaps for vector-affine codes (Theorems~\ref{thm:prime} and~\ref{thm:single}).}
 For any fixed prime characteristic $q$ (and for any fixed finite nonempty set $P$ of primes), the worst-case cut-to-capacity ratio for vector-affine codes is $\Theta(\log k)$, matching the flow--cut upper bound up to constants depending on $q$ or $P$.
 Even when a single network must be fixed before the code chooses any finite field, the ratio $\Da(k)$ is at least $\log k/\exp(358\sqrt{\log\log k})=(\log k)^{1-o(1)}$ for all sufficiently large $k$, and at most $(80/\log 2)\log k$.

 \item \emph{Conditional logarithmic gap for unrestricted codes (Theorem~\ref{thm:conditional} and Remark~\ref{rem:weak-eth}).}
 For all $k\ge2^{36}$, a tight bound $D(k)=\Theta(\log k)$ follows from either of two explicit, unproved hypotheses: a uniform spectral distance bound comparing edge and demand pairs, or the existence of a field without bounded-degree regular port expanders.
 Neither hypothesis is proved here, and we do not claim that they are equivalent.
 In particular, combining the second implication with Proposition~2.2 of Dong and Fan~\cite{dongfan} (which relies on external unrefereed preprints that we neither verify independently nor formalize in Lean~4) yields a tight bound $D(k)=\Theta(\log k)$ under the variable-count form of Weak~\#ETH.
\end{itemize}
All key results of this paper (the unconditional bounds in Theorems~\ref{thm:main}--\ref{thm:single} and both conditional implications in Theorem~\ref{thm:conditional}) are proved end to end in Lean~4 using only the three standard axioms (\lean{propext}, \lean{Classical.choice}, and \lean{Quot.sound}), and the formalization repository is at \href{https://github.com/cao-artifacts/network-coding-cut-lean4}{\nolinkurl{github.com/cao-artifacts/network-coding-cut-lean4}} (Section~\ref{sec:formal}).
The unproved hypotheses of Theorem~\ref{thm:conditional} remain explicit assumptions, and the Weak~\#ETH corollary from~\cite{dongfan} is given on paper rather than formalized.

\paragraph{Relation to prior work.}
Adler et al.~\cite[Section~8]{adler} asked whether sparsity can exceed the coding rate by a factor of order $\log n$ in undirected graphs on $n$ vertices.
The Okamura--Seymour instance already gives a strict gap, with cut bound $1$ and coding rate $3/4$~\cite[Theorem~27]{hkl}.
An earlier logarithmic separation~\cite[Theorem~6]{tr964} holds in a restricted relay model where a node can transmit only a function of its receipts from the previous time step.
Here nodes may retain all previous receipts; our bound is unbounded and grows as $\Omega(\sqrt{\log n})$, while closing the gap to $\Theta(\log n)$ or $\Theta(\log k)$ unconditionally remains open.

For information-theoretic relaxations, Dougherty, Freiling, and Zeger~\cite{dfz} separated Shannon bounds from tighter information inequalities on networks derived from matroids; Theorem~\ref{thm:shannon} compares the full-history Shannon relaxation with binary vector-affine codes rather than with unrestricted capacity.
For linear communication between all ordered pairs, Wang and Wu~\cite[\S2.1, (2.1)]{wangwu} bound edge ranks in characteristic two, and Nunley~\cite[Proposition~3 and Theorem~4]{nunley} proves a lower bound over every field and counts low-cost permutations over a common field.
By contrast, our bounds apply to a fixed list of unicast demands and control their common rate.

\paragraph{Organization.}
Section~\ref{sec:model} states the coding models and main theorems.
Sections~\ref{sec:width}--\ref{sec:split} prove Theorem~\ref{thm:main}.
Sections~\ref{sec:cayley}--\ref{sec:affine} prove Theorems~\ref{thm:shannon} and~\ref{thm:prime}, and Section~\ref{sec:single} proves Theorem~\ref{thm:single}, with supporting estimates in Appendices~\ref{sec:expansion} and~\ref{sec:hankel}.
Section~\ref{sec:conditional} establishes Theorem~\ref{thm:conditional}, and Section~\ref{sec:formal} summarizes the Lean~4 verification.

\section{Model and results}\label{sec:model}

A network $N$ consists of a finite, simple, connected undirected graph
$(V,E)$ and a nonempty list of ordered pairs $(s_i,t_i)_{i\in I}$ of distinct vertices.
The same pair may occur more than once.
Write $n=|V|$, $k=|I|$ and fix names $u_e,v_e$ for the ends of each edge.
The order of these names assigns no direction or extra capacity to the edge.
For $U\subseteq V$, let $\delta(U)$ be its edge boundary and let
$\partial_I U$ consist of the sessions with exactly one endpoint in $U$.
The \emph{cut bound} is
\[
  \Phi(N)=\min_{U:\,|\partial_I U|>0}\frac{|\delta(U)|}{|\partial_I U|}.
\]
It is unchanged if one minimizes instead over arbitrary edge deletions, dividing the number of deleted edges by the number of disconnected sessions.
Indeed, deleting a cut disconnects all pairs crossing it.
Conversely, sum the cut inequalities for the components left after a deletion.
Every disconnected pair is counted twice and every deleted edge at most twice.

\paragraph{Coding and routing.}
A protocol chooses a finite alphabet $\mathcal A$ with at least two elements, a word length $\ell\ge 0$, and $T\ge 1$ rounds.
Source $s_i$ holds $X_i\in\mathcal A^\ell$; every tuple of words must be handled correctly.
A schedule fixes the sender and receiver on each edge in each round before any source words are chosen.
The edge carries one symbol $Y_{t,e}\in\mathcal A$ in that direction; a constant can represent idleness.
The sender can use its local source words and all symbols it received in \emph{strictly earlier} rounds, with unrestricted computation and memory.
The destination must recover $X_i$ at the end from its local words and received symbols.
Equivalently, two inputs that agree on a sender's available data must yield the same transmitted symbol, and two that agree on a destination's final data must agree on its requested word.
The capacity $C$ is the supremum of $\ell/T$ over these zero-error protocols.

The fractional routing rate $R$ is the supremum of the common flow values obtained by assigning nonnegative weights to simple paths for each session, with total load at most one on each undirected edge.
To see that $R\le C$, approximate a feasible flow from below by rational path weights and retain the same total for every session.
Clearing denominators gives $a$ paths per session, with repetitions, and at most $b$ path occurrences per edge.
Give these occurrences distinct slots on that edge in each frame of $b$ rounds.
Batch $j$ crosses the $r$th edge of its path in frame $j+r$, so no transmission depends on a reception in the same round.
With $u$ batches and longest path length $L$, the rate is at least $au/[b(u+L)]$.
Letting $u$ grow gives $a/b$ in the limit.
All symbols here are projections or constants, so the argument also applies to every vector-affine class below.
Connectivity gives $R>0$.

\paragraph{Transcript entropy.}
A second capacity, $\CH$, follows the charging convention of Adler et al.~\cite[Definitions 2.2--2.4]{adler}, except that we require the normalization $B$ to be strictly positive.
The source messages are independent and uniform on possibly different finite nonempty sets.
Each transmission in a finite ordered sequence has a prescribed edge, direction and alphabet.
The same causality and zero-error requirements apply.
For each edge let $Z_e^+$ and $Z_e^-$ denote the two ordered transcripts, one in each direction.
A rate $r\ge 0$ is feasible if, for some $B>0$,
\begin{equation}\label{eq:entropy-budget}
 H(X_i)\ge rB\quad(i\in I),\qquad H(Z_e^+)+H(Z_e^-)\le B\quad(e\in E).
\end{equation}
Take the supremum over these rates.
Serializing a symbol protocol within each round and setting $B=T\log|\mathcal A|$ proves $C\le\CH$.
The charge is the joint entropy of each transcript, not the potentially larger sum of its symbol entropies.
We do not assume equality of the two capacities.
All logarithms without a subscript are natural.

\paragraph{A full-history Shannon relaxation.}
For a symbol schedule of length $T$ take one variable for each source and one for each transmission.
For a vertex $v$, let $P(v,t)$ contain its local sources and all variables received before round $t$, numbering rounds from $0$.
Allow any real set function $h$ on these variables with $h(\varnothing)=0$ that is monotone and submodular.
For sets of variables let $h(A\mid B)=h(A\cup B)-h(B)$; we omit braces around singletons.
For a common real source rank $\ell\ge0$, impose
\begin{align}
 h(\{X_i:i\in J\})&=\ell |J| &&(J\subseteq I), \nonumber\\
 h(Y_{t,e})&\le 1, &
 h(Y_{t,e}\mid P(v,t))&=0 \quad (v\text{ sends on }e\text{ in round }t), \label{eq:shannon}\\
 h(X_i\mid P(t_i,T))&=0 &&(i\in I). \nonumber
\end{align}
Let $S$ be the supremum of $\ell/T$ over all such tables, positive integer lengths and fixed schedules.
The variables for all rounds occur in a \emph{single} table.
An actual protocol induces one by taking joint entropies under independent uniform inputs in units of $\log|\mathcal A|$.
Thus $C\le S$. A feasible rank function in~\eqref{eq:shannon} need not come with encoding or decoding functions.
We use no ordering between $\CH$ and $S$.

\paragraph{Worst-case ratios.}
For a capacity or relaxation $F$, put
\[
  D_F(k)=\sup_{N:\,|I|=k}\frac{\Phi(N)}{F(N)},\qquad
  D(k)=D_C(k),\qquad \Dhist(k)=D_{\CH}(k).
\]
In each supremum the instance class is the one at the start of this section.
For intermediate constructions only, we allow loops, parallel edges and requests from a vertex to itself.
They will have been removed before any instance enters a supremum.
The classical multicommodity flow--cut bound~\cite{ar,llr}, in the explicit form of~\cite[Proposition~D.1]{cao}, gives $\Phi\le20(1+\lceil\log_2 \nu\rceil)R$ for $\nu$ distinct terminals.
Since $\nu\le 2k$ and $1+\lceil\log_2(2k)\rceil\le4\log_2 k$ for $k\ge2$, we obtain
\begin{equation}\label{eq:flow-cut}
 \Phi\le \frac{80}{\log 2}\log k\,R \qquad(k\ge2).
\end{equation}
This supplies every worst-case upper bound below, since all the denominators are at least $R$.

\begin{theorem}[Unbounded cut gap]\label{thm:main}
For every $k\ge16$ there is a network with exactly $k$ sessions, maximum degree at most three, $2k$ distinct terminal leaves, $k\le n\le k^{16}$ and $\Phi=1$, on which
\[
  \frac{\Phi}{\max\{C,\CH,S\}}\ \ge\
  \frac{\sqrt{\log k}}{62304}\ \ge\ \frac{\sqrt{\log n}}{249216}.
\]
Consequently each of $D(k),\Dhist(k),D_S(k)$ lies between
$\sqrt{\log k}/62304$ and $(80/\log 2)\log k$ and tends to infinity.
\end{theorem}

The same graph works for all three denominators.
In particular, the Shannon constraints in~\eqref{eq:shannon} suffice to prove the gap on this family.

\paragraph{Vector-affine protocols.}
Fix a prime $q$ and let the alphabet be a nonzero finite vector space over $\F_q$.
Require each actual transmitted symbol, viewed as a function of the \emph{entire} source tuple, to be affine.
The local decoding algorithms need not be affine.
Write $C_q$ for this capacity and $D_q$ for its worst cut ratio.
For a finite nonempty set $P$ of primes let $C_P=\max_{q\in P} C_q$ and write $D_P$ for the corresponding ratio.
Finally $\Ca$ allows each protocol to choose a single finite field and a finite vector alphabet over it, with affine transmissions over that field.
Restricting scalars to the prime subfield preserves affineness, and a prime field is already one of the eligible fields.
Thus $\Ca=\sup_{q\ \mathrm{prime}} C_q$ on each network.
Write $\Da=D_{\Ca}$.
The choice of field can depend on the network; one protocol cannot mix characteristics.

\begin{theorem}[Shannon barrier]\label{thm:shannon}
For every integer $m\ge1$ the network $N(2,m,4000)$ of Section~\ref{sec:cayley} satisfies
\[
 \Phi=1,\qquad C_2\le 48000/m,\qquad S\ge 1/36 .
\]
For every positive integer $j$ with $6j\ge2n$, the alternating schedule admits a Shannon table with source rank $j$ in $36j$ rounds.
Here each edge sends from $u_e$ to $v_e$ in even rounds and in reverse in odd rounds, starting at round zero.
\end{theorem}

This is a limitation on bounds valid for every feasible Shannon table.
It does not show that rate $1/36$ is achievable, or that $C$ tends to zero on this family.

\begin{theorem}[Fixed characteristics]\label{thm:prime}
For each prime $q$ there is $c_q>0$ such that $D_q(k)\ge(\log k)/c_q$ whenever $k\ge q^{32}$.
For every fixed finite nonempty set $P$ of primes there is $c_P>0$ such that $D_P(k)\ge(\log k)/c_P$ whenever $k\ge2^{64}$.
Both bounds are tight up to factors depending on the indicated prime or set, matching the upper bound $(80/\log 2)\log k$.
\end{theorem}

\begin{theorem}[All single-field vector-affine codes]\label{thm:single}
There is an absolute $c>0$ such that for every sufficiently large $k$ a network with $\Phi=1$ and exactly $k$ sessions satisfies
\[
  \frac{\Phi}{\Ca}\ge
  \frac{\log k}{\exp(c\sqrt{\log\log k})}.
\]
In particular $\Da(k)\ge(\log k)^{1-\varepsilon}$ for every $\varepsilon>0$ and all sufficiently large $k$ depending on $\varepsilon$.
\end{theorem}

In Theorem~\ref{thm:prime} the constant can depend on the characteristic.
In Theorem~\ref{thm:single} neither the network nor the constant can depend on it.

\paragraph{Notation.}
Throughout, $n$ counts vertices and $k$ counts sessions; $\Phi,R,C,\CH,S$ and the ratios $D_F$ retain their meanings.
Auxiliary letters are local to each construction.
For example, $h$ denotes a rank function in Section~\ref{sec:width} and the number of grid scales in Sections~\ref{sec:grid}--\ref{sec:split}.

\paragraph{Guide to the proofs.}
Sections~\ref{sec:width}--\ref{sec:split} prove Theorem~\ref{thm:main}: the price inequality, the grid, the cut estimate and the reduction to maximum degree three.
Readers interested only in the unbounded gap can stop there.
Sections~\ref{sec:cayley}--\ref{sec:affine} compare Shannon tables with affine codes on group networks, proving Theorems~\ref{thm:shannon} and~\ref{thm:prime}.
Section~\ref{sec:single} adds a network for large characteristics to prove Theorem~\ref{thm:single}.
The expansion and integer matrix estimates are in Appendices~\ref{sec:expansion} and~\ref{sec:hankel}.
Section~\ref{sec:conditional} returns to unrestricted codes and gives two sufficient conditions for a logarithmic gap (Theorem~\ref{thm:conditional}).

\section{Charging a transmission to incomparable regions}\label{sec:width}

Suppose a transmission enters several regions of the network at once.
Adding the corresponding cut inequalities charges the transmission once for each region.
Instead, we select regions separately for each session and charge a transmission at most once along any chain in a prescribed order.
The distinction matters when many regions separate the endpoints of a supply edge but most of them lie along a single chain.

Let $(P,\prec)$ be a finite partially ordered set, with $\prec$ denoting strict order.
Label each vertex $v$ by a down-set $I(v)\subseteq P$: if $p\prec q$ and $q\in I(v)$, then $p\in I(v)$.
The region of $p$ is $U_p=\{v:p\in I(v)\}$.
Thus $p\prec q$ implies $U_q\subseteq U_p$.
We do not require the converse, and distinct indices may describe the same region.
Write $\operatorname{width}(A)$ for the maximum cardinality of an antichain in $A\subseteq P$, with value zero for the empty set.
Define the directed and undirected prices
\begin{equation}\label{eq:width-price}
  w(x,y)=\operatorname{width}\bigl(I(y)\setminus I(x)\bigr),
  \qquad d(x,y)=w(x,y)+w(y,x).
\end{equation}
The indices in $I(y)\setminus I(x)$ are exactly those whose regions a transmission $x\to y$ enters from outside.

\begin{theorem}[Width bound]\label{thm:width}
For every such labeling, each feasible rate $r$ in the symbol model, the transcript entropy model, or the full-history Shannon relaxation satisfies
\begin{equation}\label{eq:width-bound}
  r\sum_{i\in I}d(s_i,t_i)\ \le\ \sum_{e\in E}d(u_e,v_e).
\end{equation}
The inequality holds for every fixed schedule and hence also for the respective suprema $C$, $\CH$, and $S$.
\end{theorem}

\begin{proof}
We first prove a directed inequality, keeping the order of the transmissions.
Number them $j=1,\ldots,m$ and write $Y_j$ for the symbol sent from $x_j$ to $y_j$ on edge $e_j$.
For a round schedule, order the $T|E|$ transmissions by round and break ties arbitrarily.
Strict causality ensures that the information used by a sender is available before its turn in this order.
In the transcript model we use the given event order.

Let $h$ denote the feasible rank function in the Shannon relaxation or joint entropy in the transcript model.
For an actual symbol protocol, take independent uniform source words and divide all joint entropies by $\log|\mathcal A|$, where $\mathcal A$ is its alphabet.
This gives a feasible Shannon rank function: the source ranks add, each symbol has rank at most one, and determinism and zero-error decoding give the required zero conditional ranks.
Write $b_i=h(X_i)$ for the rank of the source variable of session $i$.
We use the convention
\[
 h(A\mid B)=h(A\cup B)-h(B),
 \qquad 0\le h(A\mid B')\le h(A\mid B)\quad(B\subseteq B'),
\]
identifying each variable with the singleton containing its index.
The inequalities follow from monotonicity and submodularity.

\medskip\noindent\textit{What a region has to learn.}
Independently for each session $i$, choose a maximum antichain
$A_i\subseteq I(t_i)\setminus I(s_i)$.
At index $p$ we want to recover the variables $D_p$ given the side information $K_p$, where
\[
 \begin{aligned}
 D_p &= \{X_i:p\in A_i\},\\
 K_p &= \{X_i:s_i\in U_p\}
         \ \cup\ \{X_i:\text{some }q\in A_i\text{ satisfies }p\prec q\}.
 \end{aligned}
\]
The two sets are disjoint.
Indeed, if $p\in A_i$, the source is outside $U_p$, and the antichain condition excludes a second selected index strictly above $p$.
This is why each session can be counted at all its selected indices even though we give away its message at every strictly lower index.

After $j$ transmissions define two views of the region:
\[
 \mathcal V_p(j)= K_p\cup\{Y_a:a\le j,\ y_a\in U_p\},
 \qquad
 \mathcal V_p^+(j)=\mathcal V_p(j)\cup D_p.
\]
We include \emph{all} symbols received in the region, even those sent from inside it.
Then at every prefix,
\begin{equation}\label{eq:width-nested}
 p\prec q\quad\Longrightarrow\quad
 \mathcal V_q^+(j)\subseteq\mathcal V_p(j).
\end{equation}
Indeed, $U_q\subseteq U_p$ accounts for local sources and receptions, and every index equal to or above $q$ is strictly above $p$.
Including only boundary receptions would obscure this inclusion: a symbol entering $U_q$ could be internal to $U_p$.

The remaining rank $F_p(j)=h(D_p\mid\mathcal V_p(j))$ satisfies
\begin{equation}\label{eq:width-endpoints}
 F_p(0)=\sum_{i:\,p\in A_i} b_i,\qquad F_p(m)=0.
\end{equation}
The first identity uses source independence and $D_p\cap K_p=\varnothing$.
For the second, each $X_i\in D_p$ has $t_i\in U_p$.
The final view contains the local sources and the entire received history of $t_i$, so the decoding constraint gives $h(X_i\mid\mathcal V_p(m))=0$.
Adding these variables one at a time still costs zero by submodularity.

\medskip\noindent\textit{How much one transmission can contribute.}
Fix $j$ and write $x=x_j$, $y=y_j$.
For every $p$ form the interval $(\alpha_p,\beta_p]$ with endpoints
\[
 \alpha_p=h(Y_j\mid\mathcal V_p^+(j-1)),\qquad
 \beta_p=h(Y_j\mid\mathcal V_p(j-1)).
\]
We have $0\le\alpha_p\le\beta_p$.
If $y\in U_p$, the two views both acquire $Y_j$.
Subtracting their rank increments gives $F_p(j-1)-F_p(j)=\beta_p-\alpha_p$.
If also $x\in U_p$, the smaller view already contains the local sources and earlier receipts needed by the sender.
Causality then forces $\beta_p=\alpha_p=0$.
If $y\notin U_p$, neither view changes.
Consequently,
\begin{equation}\label{eq:width-drop}
 F_p(j-1)-F_p(j)=
 \ind_{\{p\in I(y)\setminus I(x)\}}(\beta_p-\alpha_p).
\end{equation}

For $p\prec q$, inclusion~\eqref{eq:width-nested} gives $\beta_p\le\alpha_q$.
Thus the intervals of comparable indices are disjoint.

For example, in the transcript model take $a\prec b$ and $a\prec c$ with $b,c$ incomparable.
Suppose two independent fair bits originate at a vertex labeled $\varnothing$, and their destinations have labels $\{a\}$ and $\{a,b,c\}$, respectively.
The selected antichains are $\{a\}$ and $\{b,c\}$.
Let the first transmission send the pair of bits to the second destination.
The set $K_a$ already contains the second bit, whereas $K_b$ and $K_c$ are empty.
The interval at $a$ is $(0,\log 2]$, and those at $b$ and $c$ are both $(\log 2,2\log 2]$.
Only incomparable indices charge the same part of this symbol.

To bound the interval lengths, assign a budget $\eta_j$ to the event.
In the Shannon relaxation take $\eta_j=1$, which bounds every $\beta_p$.
In the transcript model let $\mathcal H_j$ consist of all earlier symbols sent on the \emph{same edge in the same direction} and set
\[
 \eta_j=h(Y_j\mid \mathcal H_j).
\]
Whenever the event enters $U_p$, every symbol of $\mathcal H_j$ was also received there, so $\mathcal H_j\subseteq\mathcal V_p(j-1)$ and $\beta_p\le\eta_j$.
Hence all intervals counted in~\eqref{eq:width-drop} lie in $(0,\eta_j]$.
At any point of this range, the counted intervals covering that point have indices forming an antichain in $I(y)\setminus I(x)$.
Integrating the number of such intervals gives
\[
 \sum_{p\in P}\bigl(F_p(j-1)-F_p(j)\bigr)
  =\int_0^{\eta_j}
       \sum_{p\in I(y)\setminus I(x)}\ind_{\{\alpha_p<z\le\beta_p\}}\,dz
  \le \eta_j w(x,y).
\]
Sum over $j$, telescope at each $p$ using~\eqref{eq:width-endpoints}, and count each $X_i$ at its $|A_i|$ selected indices:
\begin{equation}\label{eq:width-directed}
 \sum_{i\in I} b_i w(s_i,t_i)
 =\sum_{p\in P}\sum_{i:\,p\in A_i}b_i
 \ \le\ \sum_{j=1}^m \eta_j w(x_j,y_j).
\end{equation}

\medskip\noindent\textit{Sharing the edge budget between directions.}
Reverse the order on $P$ and replace $I(v)$ by its complement in $P$.
These new labels are down-sets in the reversed order, and their directed price from $x$ to $y$ is $w(y,x)$.
Apply~\eqref{eq:width-directed} again with these labels, keeping the same transmissions and budgets.
Adding the two inequalities gives
\begin{equation}\label{eq:width-symmetric}
 \sum_{i\in I} b_i d(s_i,t_i)
 \ \le\ \sum_{e\in E}d(u_e,v_e)\sum_{j:\,e_j=e}\eta_j .
\end{equation}
In the Shannon relaxation $b_i=\ell$ and the inner sum is $T$ regardless of the directions chosen.
Dividing by $T$ proves~\eqref{eq:width-bound} for $r=\ell/T$.

In the transcript model, let $Z_e^+$ and $Z_e^-$ denote the two directional transcripts of edge $e$.
By the chain rule applied separately to each ordered list,
\[
 \sum_{j:\,e_j=e}\eta_j
 =\sum_{j:\,e_j=e} h(Y_j\mid \mathcal H_j)
 =H(Z_e^+)+H(Z_e^-).
\]
For a common budget $B>0$, this sum is at most $B$ and every $b_i$ is at least $rB$.
Substitution into~\eqref{eq:width-symmetric} and division by $B$ give the claimed bound.
The inequality is closed in $r$, so taking suprema preserves it.
\end{proof}

\paragraph{Relation to transcript and contraction bounds.}
Liu, Li, and Li use transmission order in their transcript inequality and pair conditional entropy terms in their contraction bound~\cite[Lemma~4 and Theorem~11]{liu}.
In their terminology, the protocol argument uses a separation at the boundary of each $U_p$, with given messages $K_p$ at the input and $K_p\cup D_p$ at the output.
For a transmission leaving $U_p$, all sources in the sender's component after the separation are already in $K_p$.
For an edge entering both $U_p$ and $U_q$ with $p\prec q$, the output for $q$ can supply the input for $p$.
Indeed, after deleting the boundary of $U_p$, the sender's component lies in its component after deleting the boundary of $U_q$, and $K_q\cup D_q\subseteq K_p$.
These are the two pairing conditions in~\cite[(10)--(11)]{liu}.
The interval argument implements the same comparison directly on received histories.
It lets us use the width of the entered indices as the price even when the ranks need not come from a protocol.

\paragraph{Recovering cuts.}
For any $U\subseteq V$, take a one-element poset and put its sole index in $I(v)$ exactly when $v\in U$.
Then $d(x,y)$ is the indicator that $U$ separates $x$ and $y$, so~\eqref{eq:width-bound} is the ordinary cut inequality.
In particular, $C,\CH,S\le\Phi$.
Taking $P$ to be an antichain merely adds the cut inequalities for the $U_p$.
With a nontrivial order, we instead maximize over antichains separately for each direction of each pair.

\section{A multiscale grid network}\label{sec:grid}

We want a supply edge to cost little even when it changes the labels at many scales.
We arrange the changes along two paths in a binary tree, so an antichain can contain at most two of them.
A session, in contrast, can change many labels at a single depth, where they are all incomparable.
The geometry of a two-dimensional grid determines how many labels change and where the two paths run.

\subsection{Steps and bit flips}

Fix an integer $k\ge 16$ and set
\[
 h=\lfloor\log_{16} k\rfloor,\qquad
 L=2^h,\qquad M=8^h,\qquad
 s_d=2^d\quad(1\le d\le h),\qquad
 B=\lceil 648\sqrt h\rceil .
\]
The intermediate multigraph $G$ has $M=L^2\,2^h$ sites
\[
  v=(t,b),\qquad t=(x,y)\in(\Z/L\Z)^2,\qquad b\in\{0,1\}^h .
\]
For each fixed bit string $b$ we have a sheet of the grid.
Write $b^d$ for $b$ with its $d$th bit flipped, and $e_1,e_2$ for the two positive coordinate steps.
The \emph{level-$d$ lines} are the grid lines $s_d\mid x$ or $s_d\mid y$.
These conditions are well defined modulo $L$ since $s_d\mid L$.

We use three types of undirected unit supply edges:
\begin{itemize}
\item \textbf{Steps.}
For each $(t,b)$ and $j\in\{1,2\}$, put $BL$ edges between $(t,b)$ and $(t+e_j,b)$.
\item \textbf{Switches.}
For each $(t,b)$ and $d$, put $k$ edges between $(t,b)$ and $(t,b^d)$ if $t$ is on a level-$d$ line.
Otherwise put $k$ loops at $(t,b)$.
\item \textbf{Origin edges.}
For each ordered pair $(b,b')$ put one edge between $(0,b)$ and $(0,b')$, including when $b=b'$.
\end{itemize}
Here $0$ denotes the grid origin.
We count distinct indices separately even when they give the same unordered pair of endpoints.
In particular, indexing a switch from both sheets contributes two sets of $k$ edges.
The loops keep the index sets uniform and cross no cut.
Thus
\begin{equation}\label{eq:grid-edges}
 |E(G)|=2BLM+hkM+L^2 .
\end{equation}
The steps connect each sheet, and the origin edges connect all sheets.

For every $(t,b)$ and every $d$ we request $L/s_d$ independent sessions from $(t,b)$ to $(t,b^d)$, including on the level-$d$ lines.
Both directions occur because we index the requests by their sources.
The number of these sessions is
\[
 M\sum_{d=1}^h \frac{L}{s_d}=M(L-1)<ML=16^h\le k .
\]
We add $k-M(L-1)$ sessions with both endpoints at $(0,0^h)$, where $0^h$ is the all-zero string.
This gives exactly $k$ sessions.
The loops, repeated endpoints and sessions from a site to itself are features of the intermediate graph only.
Section~\ref{sec:split} gives each session endpoint its own leaf.

\subsection{What a cut must separate}

Let $f(t,b)\in\{0,1\}$ indicate one side of a cut.
If the cut separates even one pair joined by a switch, then at least $k$ supply edges cross it, enough for all the sessions.
The other cuts satisfy
\begin{equation}\label{eq:grid-free}
 f(t,b^d)=f(t,b)
 \qquad\text{whenever }s_d\mid x\ \text{or}\ s_d\mid y .
\end{equation}
For these cuts we compare two types of changes of color.
With $(t,b)$ uniform over all $M$ sites, write
\begin{equation}\label{eq:grid-averages}
 P=\sum_{j=1}^2 \E\bigl|f(t+e_j,b)-f(t,b)\bigr|,
 \qquad
 I_d=\E\bigl|f(t,b^d)-f(t,b)\bigr| .
\end{equation}
Thus $P$ is the sum of the two step averages, with no factor of $1/2$.

We can bound $I_d$ for a single level by walking from $t$ in direction $e_1$ to the next level-$d$ line, switching sheets there and retracing the walk.
The switch costs zero by~\eqref{eq:grid-free}.
Both legs use a subset of the first $s_d$ steps from $t$ in their respective sheets.
Count all color changes on both full segments.
After averaging, translation invariance and the bijection $b\mapsto b^d$ give
\[
 I_d\le 2s_d\,\E|f(t+e_1,b)-f(t,b)|\le 2s_d P .
\]
Summing after division by $s_d$ gives $2hP$.
We obtain a smaller order in $h$ because the \emph{same} coloring obeys~\eqref{eq:grid-free} on both horizontal and vertical lines at every level.

\begin{lemma}[Grid cut inequality]\label{lem:grid-cut}
For every $h\ge 1$ and every two-coloring satisfying~\eqref{eq:grid-free},
\[
 \sum_{d=1}^h \frac{I_d}{s_d}\le 648\sqrt h\,P .
\]
\end{lemma}

Section~\ref{sec:cuts} proves Lemma~\ref{lem:grid-cut}.
The session and edge multiplicities convert the inequality directly into a cut condition.

\begin{corollary}\label{cor:grid-unit}
For every cut of $G$, the number of crossing supply edges is at least the number of separated sessions.
\end{corollary}
\begin{proof}
It remains to consider a coloring satisfying~\eqref{eq:grid-free}.
The added sessions at the origin contribute zero.
By Lemma~\ref{lem:grid-cut}, the number of separated sessions is
\[
 \sum_{d=1}^h \frac{L}{s_d}\,M I_d
 \le 648\sqrt h\,LM P\le BLM P .
\]
The last expression counts just the crossing step edges.
\end{proof}

\subsection{A tree of configurations}

We now construct the down-sets for Theorem~\ref{thm:width}.
Take a complete binary tree of height $h$.
At depth $d$ number the nodes by residues $j\in\{0,\ldots,2^d-1\}$, with the parent of $(d,j)$ given by
$(d-1,j\bmod 2^{d-1})$ for $d\ge 1$.
In particular, the path to a leaf reads its binary digits starting with the least significant digit.
For any integer $a$, let $Q(a)$ be the path with node $(d,a\bmod 2^d)$ at each depth $d$.
We use the root only to connect the two subtrees at depth one.

Write $\rho_d(z)$ for the distance from an integer representative of $z$ to $s_d\Z$, and put
\[
 r_d(t)=\min\{\rho_d(x),\rho_d(y)\}.
\]
This is the distance from $t$ to the nearest level-$d$ line.
At site $v=(t,b)$ assign bits to all nonroot nodes by
\begin{equation}\label{eq:grid-bits}
 A_v(d,j)=
 \begin{cases}
 b_d & 0\le j<r_d(t),\\
 0   & r_d(t)\le j<s_d .
 \end{cases}
\end{equation}
In particular, a flip of bit $d$ is invisible to the assignment on a level-$d$ line.
Away from the lines it changes exactly $r_d(t)$ entries at depth $d$.

The elements of the poset record whole subtrees.
For a nonroot node $p$ let $T_p$ consist of $p$ and all its descendants.
A configuration is a pair $(p,\alpha)$ with $\alpha:T_p\to\{0,1\}$.
Set
\[
 (p,\alpha)\prec(q,\beta)
 \quad\Longleftrightarrow\quad
 p\text{ is a strict descendant of }q
 \ \text{ and }\ \alpha=\beta|_{T_p}.
\]
This is a strict partial order: depth increases toward smaller elements and restrictions compose.
The configurations at a site form the down-set
\[
 I(v)=\{(p,A_v|_{T_p}):p\text{ is a nonroot node}\},
\]
since every smaller configuration is the restriction to a descendant subtree.
We use the prices
\[
 w(u,v)=\operatorname{width}\bigl(I(v)\setminus I(u)\bigr),
 \qquad d(u,v)=w(u,v)+w(v,u)
\]
of~\eqref{eq:width-price}.

To compute these widths, let $\Delta$ be the set of nodes where $A_u$ and $A_v$ differ.
The configuration of $v$ rooted at $p$ belongs to $I(v)\setminus I(u)$ exactly when $T_p$ meets $\Delta$.
Two configurations from the same site are comparable whenever their roots lie on a common path, because their assignments agree on the smaller subtree.
This gives two useful rules, valid in both directions:
\begin{itemize}
\item If $\Delta$ is covered by $a$ root-to-leaf paths, so are all roots of configurations in the difference: each such root is an ancestor of a changed node, possibly the node itself.
An antichain takes at most one configuration per path, so $w(u,v)\le a$.
\item If $\Delta$ contains $a$ nodes no two of which are ancestors of one another, the configurations rooted at those nodes belong to the difference and form an antichain.
Thus $w(u,v)\ge a$.
\end{itemize}
In particular, changing $a$ bits at one depth and no others gives width exactly $a$, since one path through each changed node suffices.

\begin{figure}[htbp]
\centering
\begin{tikzpicture}[x=0.425cm,y=0.68cm,font=\small]
  \foreach \offset in {0,18}{
    \begin{scope}[shift={(\offset,0)}]
      \foreach \dep/\startpos/\stride/\maxidx in {1/3.5/8/1,2/1.5/4/3,3/0.5/2/7,4/0/1/15}{
        \foreach \idx in {0,...,\maxidx}{
          \pgfmathsetmacro{\childpos}{\startpos+\stride*\idx}
          \draw[navy!35] (\childpos,-\dep)
            -- ({\childpos+(0.5-mod(\idx,2))*\stride},{1-\dep});
          \fill[navy!60] (\childpos,-\dep) circle (1.3pt);
        }
      }
      \foreach \res [count=\idx from 0] in {0,8,4,12,2,10,6,14,1,9,5,13,3,11,7,15}
        \node[below=5pt,inner sep=0pt,font=\scriptsize] at (\idx,-4) {$\res$};
    \end{scope}
  }
  \node at (7.5,0.65) {(a) Step from $(12,5)$ to $(13,5)$};
  \node at (25.5,0.65) {(b) Flip of bit $4$ at $(12,5)$};
  \draw[jade,line width=1.1pt] (3,-4) -- (2.5,-3) -- (1.5,-2) -- (3.5,-1)
    -- (7.5,0) -- (11.5,-1) -- (13.5,-2) -- (12.5,-3) -- (12,-4);
  \foreach \pos in {7.5,25.5}
    \draw[navy,fill=white] (\pos,0) circle (1.8pt);
  \foreach \pos/\lev in {3.5/1,1.5/2,12/4,18/4,22/4,26/4,30/4}
    \draw[white,fill=rust,line width=0.6pt] (\pos,-\lev) circle (3.4pt);
\end{tikzpicture}
\caption{\textbf{A step changes bits along at most two paths. A flip affects only one depth.}
Here $h=4$ and $b=1111$.
Large dots mark changed entries of~\eqref{eq:grid-bits}; the numbers are leaf residues.
In (a) the highlighted paths end at $12$ and $3$.
In (b) the four changed leaves are incomparable.}
\label{fig:grid}
\end{figure}
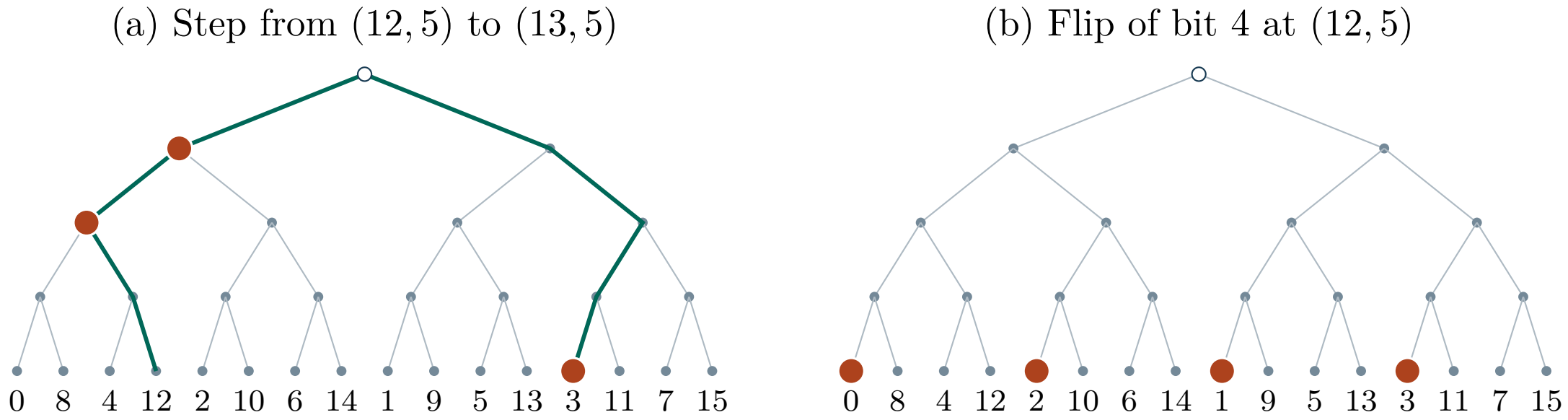

\subsection{Supply and demand prices}

\begin{proposition}\label{prop:grid-price}
The tree assignment on $G$ satisfies
\[
 \sum_{e\in E(G)} d(u_e,v_e)\le 8BLM,\qquad
 \sum_{i\in I(G)} d(s_i,t_i)\ge \frac{hLM}{4}.
\]
\end{proposition}
\begin{proof}
\emph{Steps.}
Consider a horizontal step from $(x,y)$ to $(x+1,y)$ with $b$ fixed.
At depth $d$, put $s=s_d$ and $z=x\bmod s$.
The distance $\rho_d(x)=\min\{z,s-z\}$ increases by one when $z<s/2$ and decreases by one when $z\ge s/2$, including the step from $s-1$ to $0$ modulo $s$.
Taking the minimum with the fixed integer $\rho_d(y)$ can suppress the change but cannot alter its size or sign if it survives.
If $r_d$ increases, its old value is $z$ and the only entry that can change is $j=z$.
If $r_d$ decreases, its new value is $s-1-z$ and the only entry that can change is $j=s-1-z$.
These are precisely the residues of $x$ and $-x-1$ modulo $2^d$.
Thus \emph{at all depths together} the changed nodes lie on $Q(x)\cup Q(-x-1)$.
The same argument for a vertical step uses $Q(y)\cup Q(-y-1)$.
Each step therefore has width at most two in either direction and price at most four.

For example, in Figure~\ref{fig:grid}(a) the radii change from $(0,0,3,4)$ to $(1,1,3,3)$.
The changed nodes $(1,0)$ and $(2,0)$ lie on $Q(12)$, and $(4,3)$ lies on $Q(-13)=Q(3)$.
The last two of the three nodes are incomparable, so the width is two.

\emph{Other supply edges.}
On a level-$d$ line, $r_d(t)=0$, so a switch preserves the entire assignment.
At the origin every radius is zero and all sheets have identical assignments.
These edges and the loops have price zero.
Only the $2BLM$ step edges contribute, giving the first inequality.

\emph{Sessions.}
The flip at level $d$ changes precisely the first $r_d(t)$ entries of that level and no others, as in Figure~\ref{fig:grid}(b).
Consequently
\[
 d\bigl((t,b),(t,b^d)\bigr)=2r_d(t).
\]
To average the radius, fix $d$ and write $s=s_d$.
Translation by half a period sends $\rho_d(z)$ to $s/2-\rho_d(z)$, so $\E_x\rho_d(x)=s/4$.
For fixed $x$, put $a=\rho_d(x)$ and $c=\rho_d(y)$.
Since $0\le a,c\le s/2$,
\[
 r_d(x,y)+r_d(x,y+s/2)
 =\min\{a,c\}+\min\{a,s/2-c\}\ge a .
\]
Indeed, either one of the minima equals $a$, or their sum is $s/2$.
Averaging first in $y$ and then in $x$ gives $\E_t r_d(t)\ge s/8$, also for $s=2$.
The added sessions have price zero, so
\[
 \sum_{i\in I(G)} d(s_i,t_i)
 = LM\sum_{d=1}^h \frac{2\E_t r_d(t)}{s_d}
 \ge \frac{hLM}{4} .\qedhere
\]
\end{proof}

Each depth thus contributes at least $LM/4$ to the total demand price.
The supply estimate counts a step only once across all depths.
Together the two bounds give a supply-to-demand price ratio of at most $32B/h$, even though every cut meets the unit requirement.

\section{The cut inequality on the grid}\label{sec:cuts}

Fix a coloring $f$ satisfying~\eqref{eq:grid-free}, with $P$ and $I_d$ as in~\eqref{eq:grid-averages}.
The single-level walk of Section~\ref{sec:grid} can charge the same color change at every scale.
To prove Lemma~\ref{lem:grid-cut}, we compare the costs of a given displacement with and without a switch of sheets.
Along a fixed line we can bound the \emph{difference} of their costs over all scales by charging each color change only a bounded number of times.
The second coordinate lets us arrange the displacements in odd cycles around a square.
The cycle estimate contains a term that cancels between consecutive scales and a small error from the four corners.

\subsection{Translation costs on a finer grid}

Let $a\ge 3$ be odd, to be chosen at the end.
Replace each coarse site by an $a\times a$ block of the same color:
\[
 F(z,b)=f\bigl(\lfloor z/a\rfloor,b\bigr),
 \qquad z\in(\Z/(aL)\Z)^2.
\]
We take floors coordinatewise on integer representatives and reduce the result modulo $L$.
Changing a representative by $aL$ changes its floor by $L$, so this is well defined.
This refinement is only for the proof and adds no network vertices.
With $z$ and $b$ independent and uniform, define for $v\in\Z^2$
\[
 \delta(v)=\E|F(z+v,b)-F(z,b)|,\qquad
 \delta_d^*(v)=\E|F(z+v,b)-F(z,b^d)|.
\]
Each coarse site has $a^2$ preimages, so $\delta_d^*(0)=I_d$.
A step $e_j$ leaves its block exactly when the $j$th coordinate has residue $a-1$ modulo $a$.
This event has probability $1/a$, and conditional on it the starting coarse site and bit string are still uniform.
Consequently $\delta(e_1)+\delta(e_2)=P/a$.
Translation invariance gives $\delta(-v)=\delta(v)$ and $\delta(v)\le\delta(w)+\delta(v-w)$.
Walking first along one axis and then the other thus gives
\begin{equation}\label{eq:cuts-shift}
 |\delta(v)-\delta(w)|\le\delta(v-w),\qquad
 \delta(v)\le\sum_{j=1}^2 |v_j|\delta(e_j)\le \|v\|_\infty P/a .
\end{equation}

We use the following identity twice.
For colors $A,A',p\in\{0,1\}$, put
\begin{equation}\label{eq:cuts-excess}
 \epsilon(A,A';p)
 =\frac{|A-p|+|A'-p|-|A-A'|}{2}
 =\ind_{\{A=A'\ne p\}} .
\end{equation}
Indeed, if the endpoints differ, $p$ agrees with one of them.
If they agree, going through $p$ adds either zero or two color changes.

\subsection{Charging flips to color changes along a line}

Set $\tau_d=4s_d$ for $1\le d\le h$.
The key is to use the same line for every $d$.

\begin{lemma}\label{lem:cuts-line}
For every $u\in\Z^2$ with $\|u\|_\infty=a$,
\[
 \sum_{d=1}^h
 \frac{\delta_d^*(\tau_d u)-\delta(\tau_d u)}{\tau_d}
 \le 50\,\delta(u)\le 50P .
\]
\end{lemma}

\begin{proof}
Interchanging the axes if necessary, write $u=(\sigma a,v)$ with $\sigma\in\{-1,1\}$ and $|v|\le a$.
Choose $r\in\{0,\ldots,a-1\}$, $c\in\Z/(aL)\Z$ and $b\in\{0,1\}^h$ independently and uniformly.
For integer indices $0\le j\le 5L$ set
\[
 z_j=(r+\sigma aj,c+vj)\pmod{aL},\qquad
 Y_j(w)=F(z_j,w),\qquad X_j=Y_j(b).
\]
If $J$ is independent and uniform on any block of $L$ consecutive indices, then $z_J$ is uniform on the fine grid.
Indeed, the first coordinate determines $r$ by reduction modulo $a$ and then determines $J$ modulo $L$, hence uniquely in the block.
Given $r,J$, the second coordinate is a translate of the independent uniform $c$.
In particular, no condition on the common divisors of $v$ and $aL$ is needed.

For $0\le j<L$, let $Q_d(j)$ be the first odd multiple of $s_d$ strictly after $j$.
Writing $Q=Q_d(j)$, we have
\[
 j<Q\le j+2s_d<j+\tau_d\le 5L,\qquad
 \left\lfloor\frac{r+\sigma aQ}{a}\right\rfloor=\sigma Q .
\]
Since $s_d$ divides both $Q$ and $L$, the first coarse coordinate at $z_Q$ is a multiple of $s_d$, even after reduction modulo $L$.
Thus $Y_Q(b^d)=Y_Q(b)$ by~\eqref{eq:grid-free}.
Define the event
\[
 E_{d,j}=\{X_j=X_{j+\tau_d}\ne X_{Q_d(j)}\}.
\]
Now take $J$ uniform on $\{0,\ldots,L-1\}$ independently of $r,c,b$ and put $Q=Q_d(J)$.
Using $z_{J+\tau_d}=z_J+\tau_d u$, we obtain
\begin{align*}
 \delta_d^*(\tau_d u)
 &=\E |Y_J(b^d)-Y_{J+\tau_d}(b)|\\
 &\le \E\bigl[|Y_J(b^d)-Y_Q(b^d)|+|Y_Q(b)-Y_{J+\tau_d}(b)|\bigr]\\
 &=\E\bigl[|X_J-X_Q|+|X_Q-X_{J+\tau_d}|\bigr]\\
 &=\delta(\tau_d u)+2\Pr(E_{d,J}).
\end{align*}
The second equality changes variables $b\mapsto b^d$ in the first summand only, since $Q$ does not depend on $b$.
The last equality uses \eqref{eq:cuts-excess}.

Fix $r,c,b$ and partition the sequence $X_0,\ldots,X_{5L}$ into maximal constant runs.
For each pair $(d,j)$ for which $E_{d,j}$ holds, charge weight $1/\tau_d$ to the run containing $Q_d(j)$.
Both $j$ and $j+\tau_d$ have the opposite color, so the entire run lies strictly between those indices.
In particular, the run has a color change immediately to its left.
We count the total weight charged to any one run in two steps.

\begin{enumerate}[label=(\roman*)]
\item Let $s_*$ be the smallest $s_d$ among charges to this run, assuming it receives any.
The charge at this smallest scale confines the run to an interval of length $4s_*$.
Every index $Q_d(j)$ charged to the run is divisible by $s_*$, since the scales are powers of two.
Even counting both endpoints, at most five distinct multiples of $s_*$ fit in such an interval.
\item A fixed index $Q$ determines $d$ uniquely: $2^d$ divides $Q$ but $2^{d+1}$ does not.
This is why we used odd multiples.
The starting indices $j$ lie in $[Q-2s_d,Q)$; the coarser bound of $\tau_d$ choices will suffice.
Their combined weight is at most one.
\end{enumerate}

Distinct charged runs have distinct preceding changes.
The count therefore gives
\begin{equation}\label{eq:cuts-runs}
 \sum_{d=1}^h\frac{1}{\tau_d}\sum_{j=0}^{L-1}\ind_{E_{d,j}}
 \le 5\sum_{j=0}^{5L-1}|X_{j+1}-X_j| .
\end{equation}
The runs are intervals of integer indices, even when the line revisits a grid point.
In each of the five consecutive blocks of $L$ starting indices on the right, uniformity of the sampled point gives an expected $L\delta(u)$ changes.
Taking expectations over $r,c,b$ in \eqref{eq:cuts-runs} and dividing by $L$ gives
\[
 \sum_{d=1}^h\frac{\Pr(E_{d,J})}{\tau_d}
 \le \frac{5}{L}\cdot 5L\delta(u)=25\delta(u).
\]
The factor two from \eqref{eq:cuts-excess} gives the first assertion, and \eqref{eq:cuts-shift} gives the second.
\end{proof}

\subsection{Odd cycles of nearly opposite points}

Starting at $(a,-a)$, traverse the boundary of $[-a,a]^2$ counterclockwise in steps of length two.
Denote the successive points by $u_i$, with indices in $\Z/(4a)\Z$, and write $\E_i$ for the uniform average over these indices.
For a positive integer $\tau$ put
\[
 H(\tau)=\E_i\delta(\tau u_i),\qquad
 G_d(\tau)=\E_i\delta_d^*(\tau u_i).
\]
Since $\|u_i\|_\infty=a$, we have $0\le H(\tau)\le \tau P$ by \eqref{eq:cuts-shift}.

\begin{figure}[tb]
\centering
\begin{tikzpicture}[x=0.28cm,y=0.28cm,font=\small,
  chord/.style={navy,thick,-{Stealth[length=2mm]}},
  diameter/.style={rust,dashed,thick,-{Stealth[length=2mm]}}]
  \foreach \offset in {0,17,34}{
    \begin{scope}[shift={(\offset,0)}]
      \draw[black!45] (-5,-5) rectangle (5,5);
      \foreach \t/\s in {-5/5,-3/3,-1/1,1/-1,3/-3}{
        \foreach \pt in {(5,\t),(\s,5),(-5,\s),(\t,-5)}
          \fill[black!65] \pt circle[radius=1pt];
      }
    \end{scope}
  }
  \begin{scope}
    \draw[chord] (5,-5) -- (-1,5);
    \draw[chord] (-1,5) -- (-3,-5);
    \draw[chord] (-3,-5) -- (5,3);
    \draw[chord] (5,3) -- (-5,1);
    \draw[chord] (-5,1) -- (5,-5);
    \node[right] at (5,-5) {$0$};
    \node[above] at (-1,5) {$8$};
    \node[below] at (-3,-5) {$16$};
    \node[right] at (5,3) {$4$};
    \node[left] at (-5,1) {$12$};
  \end{scope}
  \begin{scope}[shift={(17,0)}]
    \draw[chord] (-5,1) -- (5,3);
    \draw[diameter] (-5,-1) -- (5,1);
    \node[left] at (-5,1) {$12$};
    \node[right] at (5,3) {$4$};
    \node[left] at (-5,-1) {$13$};
    \node[right] at (5,1) {$3$};
  \end{scope}
  \begin{scope}[shift={(34,0)}]
    \draw[chord] (-5,-3) -- (3,5);
    \draw[diameter] (-5,-5) -- (5,5);
    \node[left] at (-5,-3) {$14$};
    \node[above] at (3,5) {$6$};
    \node[left] at (-5,-5) {$15$};
    \node[right] at (5,5) {$5$};
  \end{scope}
\end{tikzpicture}
\caption{\textbf{The shift by $2a-2$ gives odd cycles while preserving most diameter vectors.}
Labels are indices for $a=5$.
Left: one cycle of $\pi$.
Middle: the chord from $u_{\pi(i)}$ to $u_i$ (solid) and the diameter ending at $u_{i-1}$ (dashed) have equal vectors for $i=4$.
Right: for $i=6$ the diameter exceeds the chord by $(2,2)$.}
\label{fig:cuts-chords}
\end{figure}
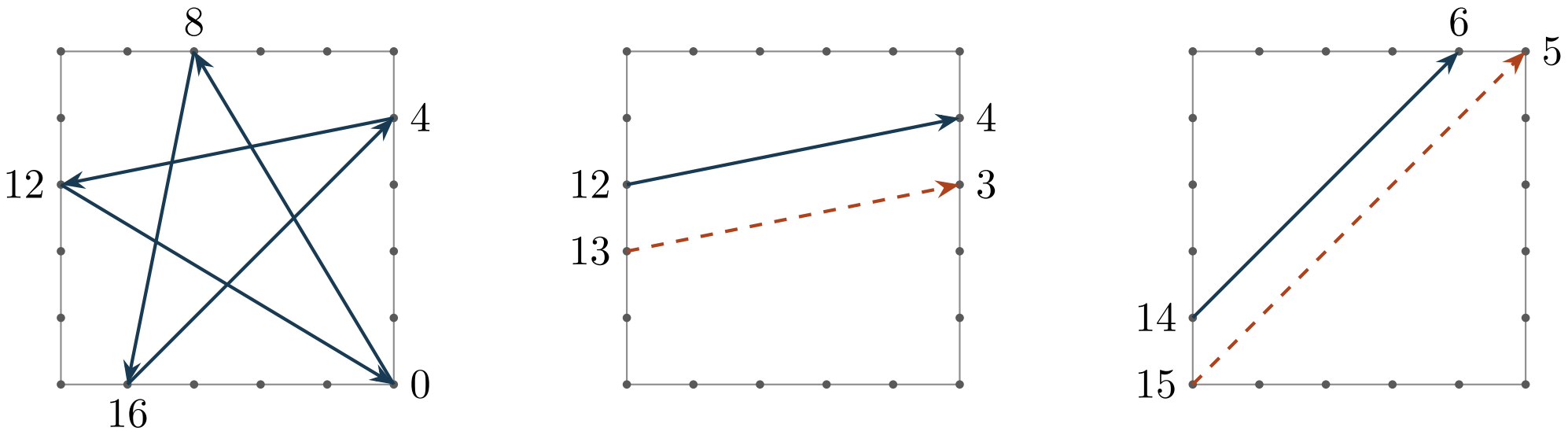

Pairing opposite points would give displacements $2\tau u_i$, exactly the ones needed at the next scale.
However, a binary coloring can disagree on every opposite pair.
Instead we stop two positions short of the opposite point and use the permutation
\[
 \pi(i)=i+2a-2\pmod{4a}.
\]
Writing $a=2m+1$, we have $\gcd(4a,2a-2)=4\gcd(2m+1,m)=4$.
Thus $\pi$ has four cycles of odd length $a$.
This choice still gives the desired displacements except at four indices (Figure~\ref{fig:cuts-chords}).

Indeed, $u_{i+2a}=-u_i$, so
\[
 u_i-u_{\pi(i)}-2u_{i-1}
 =u_i+u_{i-2}-2u_{i-1}
 =(u_i-u_{i-1})-(u_{i-1}-u_{i-2}).
\]
The two steps agree unless $u_{i-1}$ is a corner.
At a corner they are perpendicular and each has length two, so their difference has maximum norm two.
By \eqref{eq:cuts-shift}, averaging over $i$ gives
\begin{equation}\label{eq:cuts-chord}
 \E_i\delta\bigl(\tau(u_i-u_{\pi(i)})\bigr)
 \ge H(2\tau)-\frac{4}{4a}\frac{2\tau P}{a}
 =H(2\tau)-\frac{2\tau P}{a^2}.
\end{equation}

Fix $d$, put $\tau=\tau_d$, and fix $z,b$.
Use two center colors and one set of boundary colors:
\[
 p=F(z,b),\qquad p'=F(z,b^d),\qquad A_i=F(z+\tau u_i,b).
\]
On each odd cycle at least one pair $A_i,A_{\pi(i)}$ agrees, since alternating two colors cannot close an odd cycle.
If $p\ne p'$, each agreeing pair contributes exactly one to
$\epsilon(A_i,A_{\pi(i)};p)+\epsilon(A_i,A_{\pi(i)};p')$ by \eqref{eq:cuts-excess}.
If $p=p'$, nonnegativity suffices.
There are four cycles and $4a$ indices, whence
\begin{align*}
 |p-p'|
 &\le a\,\E_i\bigl[\epsilon(A_i,A_{\pi(i)};p)+\epsilon(A_i,A_{\pi(i)};p')\bigr]\\
 &=a\,\E_i\bigl[|A_i-p|+|A_i-p'|-|A_i-A_{\pi(i)}|\bigr].
\end{align*}
For the equality, each endpoint occurs twice with coefficient $1/2$ in the two center comparisons, since $\pi$ permutes the indices.
Average over $z,b$.
The two center comparisons give $H(\tau)$ and $G_d(\tau)$, respectively.
For the last term, translating $z$ by $\tau u_{\pi(i)}$ gives the left side of \eqref{eq:cuts-chord}.
We conclude that
\begin{equation}\label{eq:cuts-level}
 I_d\le a\left(H(\tau_d)+G_d(\tau_d)-H(2\tau_d)
                      +\frac{2\tau_d P}{a^2}\right).
\end{equation}

\subsection{Summing the scales}

\begin{proof}[Proof of Lemma~\ref{lem:grid-cut}]
Write $H+G_d=2H+(G_d-H)$ in \eqref{eq:cuts-level}.
Averaging Lemma~\ref{lem:cuts-line} over the directions $u_i$ gives
\[
 \sum_{d=1}^h\frac{G_d(\tau_d)-H(\tau_d)}{\tau_d}\le 50P .
\]
For the remaining translation terms set $\tau_{h+1}=2\tau_h$.
Since $\tau_{d+1}=2\tau_d$,
\[
 \sum_{d=1}^h\frac{2H(\tau_d)-H(2\tau_d)}{\tau_d}
 =2\left(\frac{H(\tau_1)}{\tau_1}
          -\frac{H(\tau_{h+1})}{\tau_{h+1}}\right)\le 2P .
\]
Dividing \eqref{eq:cuts-level} by $s_d=\tau_d/4$ and summing now yields
\[
 \sum_{d=1}^h\frac{I_d}{s_d}
 \le 4a\left(50+2+\frac{2h}{a^2}\right)P .
\]
The odd cycles cost a factor $a$, while the accumulated corner error costs order $h/a$.
Choose $a=2\lfloor\sqrt h\rfloor+1$.
For $h\ge 1$ this is odd, at least three, and satisfies $\sqrt h\le a\le 3\sqrt h$.
The right side is at most $4\cdot 3\sqrt h\,(50+2+2)P=648\sqrt h\,P$.
\end{proof}

\section{From the grid to simple networks}\label{sec:split}

A high-degree vertex cannot simply be replaced by a tree: one tree edge may then separate many sessions.
We need the internal cut of a replacement to pay for every external attachment whose side changes when the replacement is contracted.
Two layers of paths suffice.

\begin{lemma}[Splitting vertices]\label{lem:split}
Let $G$ be a connected unit multigraph with $k\ge1$ sessions, allowing loops and sessions with identical endpoints.
Suppose every cut crosses at least as many supply edges as it separates sessions.
There is a simple connected network $\widetilde G$ of maximum degree at most three, with the same $k$ sessions attached to $2k$ distinct leaves and $\Phi(\widetilde G)=1$.
It has
\[
  2|V(G)|\,p^2+2k \quad\text{vertices},\qquad p=2(|E(G)|+k)+1.
\]
Every vertex labeling of $G$ can be copied to $\widetilde G$ without changing either total price for any pair price that vanishes on the diagonal.
A symbol protocol on $\widetilde G$ also projects to one on $G$ with the same source words, rounds and transmitted functions on the original edges.
\end{lemma}

\begin{proof}
Replace each old vertex by $p$ row paths and $p$ column paths, each with $p$ vertices indexed from $0$ to $p-1$.
At every position $(i,j)$ join vertex $j$ of row $i$ to vertex $i$ of column $j$ by a separate link.
All these paths are vertex-disjoint before the links are added.
Use vertex $0$ of each row as an attachment point.
Number all edge ends and session ends in the entire multigraph injectively by $1,\ldots,p-1$.
An end numbered $i$ attaches at row $i$ of its old vertex.
Join the two attachments of each old edge, and give each session end a fresh leaf adjacent to its attachment.
The leaves are now the terminals.

The internal paths and links connect each replacement and leave one available incidence at each attachment.
Distinct ends, including the two ends of a loop, have distinct attachments.
Even an old loop now connects two different rows and cannot duplicate an internal edge.
These observations prove all graph assertions except the cut bound.

Color the new vertices with two colors.
Within one replacement, choose a color to represent the old vertex as follows.
If some column has no bichromatic path edge or bichromatic link to any row, choose its color.
Every row whose attachment differs from this color contains a bichromatic path edge before reaching that column.
If there is no such column, each column accounts for at least one distinct bichromatic edge, enough to cover all $p$ rows for either choice of representative.
In either case the number of attachment colors that must change is at most the number of internal cut edges.

Let $F_E$ and $F_I$ count changed attachments for edge ends and session ends, respectively.
Write $B_{\rm ext},B_{\rm int},B_{\rm leaf}$ for the numbers of cut edges of the three kinds.
After rounding to representative colors, at most $B_{\rm ext}+F_E$ old edges cross.
The unit cut condition on $G$ therefore bounds the number of separated old sessions by the same quantity.
Returning to the leaf colors can increase this count by at most $F_I+B_{\rm leaf}$.
Since $F_E+F_I\le B_{\rm int}$, the desired inequality follows.
The cut isolating any one terminal leaf gives equality.

Each replacement, including its leaves, inherits the old vertex's label.
Every internal edge and leaf edge then has zero price, while original edges and sessions retain their endpoint prices.
For the protocol assertion, one processor at each old vertex simulates all processors in its replacement, including its leaves.
It knows the local source words and can reconstruct all internal traffic round by round from the earlier external receptions.
It copies the scheduled external transmissions unchanged.
At the end it can run every decoder in the replacement.
In particular, a global affine identity on each external transmission is preserved.
\end{proof}

\begin{proof}[Proof of Theorem~\ref{thm:main}]
Apply Lemma~\ref{lem:split} to the multigraph of Section~\ref{sec:grid}, using Corollary~\ref{cor:grid-unit}.
Copy its poset labels to the new network.
For any of the three rates $r=C,\CH,S$, Theorem~\ref{thm:width} and Proposition~\ref{prop:grid-price} give
\[
  r\,\frac{hLM}{4}\le 8BLM,\qquad
  r\sqrt h\le 32\cdot649=20768 ,
\]
where $B=\lceil648\sqrt h\rceil\le649\sqrt h$.
Since $k<16^{h+1}$ and $h\ge1$, we have $\sqrt{\log k}\le 3\sqrt h$.
The unit cut value now gives the lower bound in terms of $k$.

For the vertex count, use $h,L,M\le k$ and $B\le1400h$ in~\eqref{eq:grid-edges}.
This gives $|E(G)|\le2802k^3$, hence $p\le5607k^3\le k^7$ for $k\ge16$.
There are at most $2k^{15}+2k\le k^{16}$ vertices, and the leaves alone give $n\ge k$.
Thus $\sqrt{\log n}\le4\sqrt{\log k}$.
Finally,~\eqref{eq:flow-cut} supplies the common upper estimate for the three worst-case ratios, and the lower estimate diverges.
\end{proof}

\section{A family of networks from finite groups}\label{sec:cayley}

On the grid, Shannon inequalities suffice to bound the rate by a quantity tending to zero.
On the networks in Theorem~\ref{thm:shannon}, the same inequalities allow a constant rate even as $C_2$ tends to zero.
The construction separates two requirements.
For every cut, expansion bounds the smaller of the two endpoint counts by the number of crossing edges, irrespective of how we pair the endpoints.
For the affine upper bound, we choose a particular pairing using multiplication in a finite field.

\subsection{The supply steps and the demand permutation}

Fix a prime $q$ and an integer $m\ge 1$.
Let $K=\F_{q^{2m}}$, choose a generator $\alpha$ of $K^\times$, and put $\Gamma=\SL_3(K)$.
For distinct $i,j\in\{1,2,3\}$ and $t\in K$, write $E_{ij}(t)=I_3+t e_i e_j^{\mathsf T}$, where the $e_i$ are the standard column vectors.
Use the twelve generators and the shift
\[
  \Sigma=\{E_{ij}(t):i\ne j,\ t\in\{1,\alpha\}\},
  \qquad
  a=\operatorname{diag}(\alpha^m,\alpha^{-m},1).
\]
The matrices in $\Sigma$ are distinct since $\alpha$ has order $q^{2m}-1>1$.
In the Cayley graph on $\Gamma$, a supply step takes $x$ to $xg$ for $g\in\Sigma$.
The demand permutation takes $x$ to $xa$.

Since $\alpha$ generates $K^\times$, it generates $K$ over $\F_q$, so $1,\alpha,\ldots,\alpha^{2m-1}$ form a basis.
Multiplication by $\alpha$ sends only one of the first $m$ basis elements outside their span.
Multiplication by $\alpha^m$ sends all $m$ of them onto the last $m$ elements.
The first diagonal entry of $a$ performs this second operation, and the second entry keeps the determinant equal to one.

Lubotzky and Zelmanov~\cite[\S4]{lz} use low powers of field generators in examples of poor dimension expansion.
The notes~\cite[\S5.2, Theorem M2]{middle} use this group in characteristic two, the twelve generators, and low-degree subspaces to compare generator pairs with an average over all pairs.
Here each session uses the same prescribed shift $a$ relative to its starting point.
Tomar~\cite[Corollary 6.2]{tomar} uses degree filtrations for a related geometric separation over a function field.

\paragraph{The network $N(q,m,b)$.}
Fix an integer $b\ge 1$.
The core consists of the elements of $\Gamma$.
For every $(x,g)\in\Gamma\times\Sigma$ introduce $b$ distinct vertices $z_{x,g,r}$, $1\le r\le b$, and the undirected paths
\[
   x \ \text{--}\ z_{x,g,r}\ \text{--}\ xg .
\]
Every midpoint belongs to just one such path.
Attach a new leaf $x^-$ to each $x$.
These are all the supply edges, each of shared capacity one.
The sessions are indexed by $x\in\Gamma$, with
\[
   s_x=x^-,\qquad t_x=xa .
\]

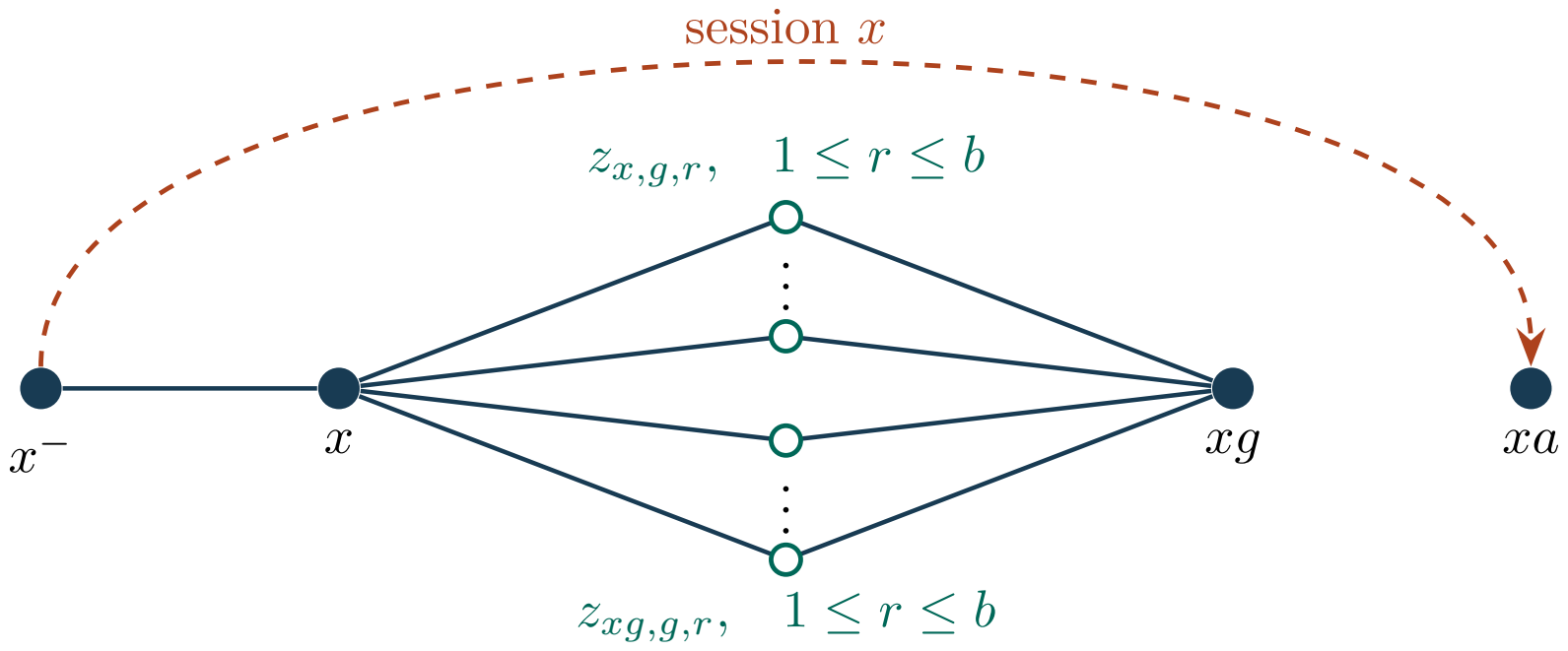
\begin{figure}[tb]
\centering
\begin{tikzpicture}[
  core/.style={circle,fill=navy,inner sep=2.8pt},
  mid/.style={circle,draw=jade,fill=white,line width=.9pt,inner sep=2pt},
  supply/.style={navy,line width=.85pt},
  font=\small]
  \node[core,label=below:$x^-$] (l) at (-2,0) {};
  \node[core,label=below:$x$] (x) at (0,0) {};
  \node[core,label=below:$xg$] (y) at (6,0) {};
  \node[core,label=below:$xa$] (a) at (8,0) {};
  \draw[supply] (l) -- (x);
  \foreach \h in {1.15,.35,-.35,-1.15}{
    \draw[supply] (x) -- (3,\h) -- (y);
    \node[mid] at (3,\h) {};
  }
  \node at (3,.79) {$\vdots$};
  \node at (3,-.71) {$\vdots$};
  \node[above,text=jade] at (3,1.22) {$z_{x,g,r}$,\quad $1\le r\le b$};
  \node[below,text=jade] at (3,-1.22) {$z_{xg,g,r}$,\quad $1\le r\le b$};
  \draw[rust,dashed,line width=.9pt,-{Stealth[length=2.6mm]}]
    (l) .. controls (-2,2.85) and (8,2.85) .. node[above] {session $x$} (a);
\end{tikzpicture}
\caption{\textbf{In characteristic two, $x$ and $xg$ are joined by $2b$ distinct two-edge paths.}
The upper and lower sets of midpoints correspond to the two ordered occurrences.
Only the supply edges for this leaf and generator pair are shown. The dashed arrow marks the demand from $x^-$.}
\label{fig:cayley}
\end{figure}

The ordered pair $(x,g)$ specifies where to put paths; it does not prescribe a transmission direction.
We do not append inverses to $\Sigma$.
In odd characteristic a reverse traversal from $xg$ to $x$ uses $g^{-1}=E_{ij}(-t)$ when $g=E_{ij}(t)$.
In characteristic two, $g^2=1$, so $(x,g)$ and $(xg,g)$ already specify two sets of $b$ paths between the same two core vertices (Figure~\ref{fig:cayley}).

\subsection{Expansion measured by session endpoints}

For $U\subseteq\Gamma$, count ordered occurrences crossing the cut in either direction:
\[
 B(U)=\bigl|\{(x,g)\in\Gamma\times\Sigma:
                \ind_U(x)\ne\ind_U(xg)\}\bigr|.
\]

\begin{lemma}[Expansion of the core]\label{lem:expand}
For every $m\ge 1$ and every choice of $\alpha$ as above,
\begin{equation}\label{eq:cayley-expand}
  2\min\{|U|,|\Gamma\setminus U|\}\le b B(U)
  \qquad (U\subseteq\Gamma)
\end{equation}
holds with $b=4000q^2$ for every prime $q$.
For $q=2$ it holds with $b=4000$.
\end{lemma}

Appendix~\ref{sec:expansion} proves Lemma~\ref{lem:expand} by a finite Fourier argument based on relative property~$(T)$ and bounded generation~\cite{shalom,kn}.
For fixed $q$ the number of paths per ordered occurrence can thus be chosen independently of $m$.

For any network and any $W\subseteq V$, define the endpoint count
\[
  M(W)=\sum_{i\in I}\bigl(\ind_W(s_i)+\ind_W(t_i)\bigr).
\]
This counts both endpoints of a session contained in $W$, even though that session contributes nothing to the cut demand.

\begin{lemma}[The subdivided network]\label{lem:cayley-net}
Suppose $b$ satisfies~\eqref{eq:cayley-expand}.
Then $N(q,m,b)$ is simple and connected, with pairwise distinct session endpoints and $\Phi=1$.
Its sizes are
\[
  k=|\Gamma|\le q^{16m},\qquad
  n=(12b+2)k,\qquad
  |E|=(24b+1)k .
\]
Moreover,
\begin{equation}\label{eq:cayley-mass}
  \min\{M(W),M(V\setminus W)\}\le|\delta(W)|
  \qquad (W\subseteq V).
\end{equation}
\end{lemma}

\begin{proof}
No generator is the identity, so each midpoint has two different core neighbors.
Every edge has one endpoint outside the core, and that endpoint identifies a unique midpoint or leaf.
There are therefore no loops or parallel edges.
If a cut separates no edges, it cannot separate $x$ from $xg$ for any $(x,g)$.
By~\eqref{eq:cayley-expand} all core vertices then lie on the same side, as do all their neighbors.
Thus the graph is connected.
Right multiplication by $a$ permutes the core, so each core vertex is the destination of exactly one session, and all sources are distinct leaves.

Write $Q=|K|$.
Counting ordered independent columns gives $(Q^3-1)(Q^3-Q)(Q^3-Q^2)$ invertible matrices.
Their determinants are equally distributed over $K^\times$ by scaling the last column.
It follows that
\[
  |\Gamma|=(Q^3-1)(Q^3-Q)Q^2\le Q^8=q^{16m}.
\]
Each $x$ accounts for one session, one core vertex, one leaf, and $12b$ midpoints.
Those midpoints contribute $24b$ edges, and the leaf contributes one.

Fix $W$ and put $U=W\cap\Gamma$.
Let $\lambda$ count the leaf edges crossing the cut.
Each of the $B(U)$ occurrences contributes $b$ paths with endpoints on opposite sides.
Each path contributes at least one cut edge regardless of where its midpoint lies, and all $bB(U)$ paths are edge-disjoint.
Hence
\[
  |\delta(W)|\ge bB(U)+\lambda
    \ge 2\min\{|U|,|\Gamma\setminus U|\}+\lambda.
\]
Exactly $|U|$ destinations lie in $W$.
At most $|U|+\lambda$ sources lie there, since every leaf in $W$ with its core vertex outside $W$ contributes to $\lambda$.
Thus $M(W)\le 2|U|+\lambda$, and the same argument gives $M(V\setminus W)\le 2|\Gamma\setminus U|+\lambda$.
This proves~\eqref{eq:cayley-mass}.
Each separated session contributes one endpoint to each side, so $|\partial_I W|\le |\delta(W)|$.
The cut consisting of all source leaves separates $k$ sessions and exactly $k$ edges, proving equality.
\end{proof}

\subsection{Bridges and exact session counts}

The group order restricts the available session counts.
We also need to combine several networks before a protocol chooses its field.
In both cases we keep all demands internal to their original networks.

\begin{lemma}[Joining and padding]\label{lem:pad}
Let $N_1,\ldots,N_d$ be disjoint networks, $d\ge 1$, with $k_j$ sessions and $\Phi(N_j)=1$ for each $j$.
For every integer $k\ge\sum_j k_j$ there is a network $\widehat N$ with exactly $k$ sessions and $\Phi(\widehat N)=1$ such that, for every $j$ and every prime $q$,
\[
 C(\widehat N)\le C(N_j),\qquad
 C_q(\widehat N)\le C_q(N_j),\qquad
 \Ca(\widehat N)\le \Ca(N_j).
\]
The same $\widehat N$ works for all $q$, so the bound also holds for $C_P$ by taking the maximum over any fixed nonempty finite set $P$ of primes.
\end{lemma}

\begin{proof}
Join two networks by a single supply edge between arbitrary vertices, adding no session.
The resulting graph remains simple and connected.
The separated session count of a cut is the sum of the two counts on its restrictions, and its supply count is at least the corresponding sum.
Thus the unit rate still satisfies every cut.
Conversely, extend a tight cut of the first network by placing the entire second network on the side of the first bridge endpoint.
This preserves both counts and proves that the cut bound is one.

To project a protocol onto the first network, fix all source words in the second network to constants and keep the original schedule on the first network.
Let $v$ be the bridge endpoint in the first network.
At the start of round $t$, vertex $v$ can simulate the bridge and the entire second network through all earlier rounds using the fixed inputs, its local words and the symbols it has received on the retained edges.
Initially the histories are empty.
Given the simulated histories, strict causality lets $v$ compute all round-$t$ transmissions in the second network and on the bridge before receiving any round-$t$ symbols.
It can also compute its own scheduled transmissions in the first network.
This proves the simulation by induction, including the final decoding, without changing the alphabet, $\ell$, or $T$.

For an affine protocol choose the fixed words to be zero.
Every retained wire function is then the original affine function composed with the linear inclusion $X\mapsto(X,0)$.
This preserves the field and the vector alphabet.
The projection works in either direction, so taking suprema gives the claimed bounds for a single join.

Repeat the join until all $d$ networks are connected.
If $h=k-\sum_j k_j>0$, join one more component, a star with $h$ leaves and a session from its center to each leaf.
Its separated session count equals its crossing edge count on every cut.
If $h=0$ no star is needed.
Successive projections give the bounds for every original network, independently of any later choice of field.
\end{proof}

\section{What a full-history Shannon relaxation permits}\label{sec:shannon}

An upper bound on $S(N)$ must hold for every fixed schedule.
We exhibit one schedule on which the endpoint expansion of Section~\ref{sec:cayley} guarantees a constant relaxed rate.
The construction needs no group structure.

\begin{proposition}[Endpoint expansion]\label{prop:shannon-expansion}
Suppose that $s_i\ne t_i$ for each of the $k\ge 1$ sessions and that, for some $c>0$,
\begin{equation}\label{eq:shannon-expansion}
   \min\{M(W),M(V\setminus W)\}\le c\,|\delta(W)|
   \qquad (W\subseteq V),
\end{equation}
where $M(W)$ counts all source and sink endpoints in $W$ with multiplicity.
For every integer $L\ge 2n$, the alternating schedule of $6L$ rounds admits a full-history Shannon rank with common source rank $\ell=L/(6c)$.
In particular, $S(N)\ge 1/(36c)$.
\end{proposition}

We construct one rank function on all sources and transmissions.
To assign a rank to a set of variables, we may include the histories of selected vertices in the calculation.
Including a vertex's history incurs charges for its local sources and incoming transmissions, but allows us to include its outgoing transmissions at no additional cost.
To account for decoding, we also waive charges for a source if we include the history of its sink through the end.
The main difficulty is to allow these waivers while keeping all sources independent.

\subsection{A rank formula for the alternating schedule}

Fix $L$ as in Proposition~\ref{prop:shannon-expansion}.
Group the rounds into $3L$ stages, indexed by $0\le r<3L$.
In round $2r$ each edge $e$ carries a symbol from $u_e$ to $v_e$; in round $2r+1$ it carries a symbol in the opposite direction.
Write $\mathcal D=E\times\{0,1\}$, with $a=(e,\varepsilon)$ denoting the directed use of $e$ in position $\varepsilon$ of a stage.
Its sender and receiver are $\operatorname{tail}(a)$ and $\operatorname{head}(a)$.
Let
\[
   Z_{r,a}=Y_{2r+\varepsilon,e},\qquad
   \mathcal U=\{X_i:i\in I\}\ \cup\
      \{Z_{r,a}:0\le r<3L,\ a\in\mathcal D\}.
\]
This is just a reindexing of the ground set in Section~\ref{sec:model}.
In particular, the two uses of an edge occupy separate physical rounds.

For any query $Q\subseteq\mathcal U$, consider a decreasing sequence of vertex sets
\[
   \mathbf W=(W_0,\ldots,W_{3L}),\qquad
   V\supseteq W_0\supseteq W_1\supseteq\cdots\supseteq W_{3L}.
\]
Membership in $W_r$ selects the history of a vertex up to the start of stage $r$, with $W_{3L}$ referring to the end of communication.
Define
\begin{align*}
   J &= \{i:X_i\in Q\text{ or }s_i\in W_0\},\\
   A_r &= \#\{a\in\mathcal D:
               \operatorname{tail}(a)\notin W_r,\ \ (Z_{r,a}\in Q\text{ or }\operatorname{head}(a)\in W_{r+1})\},\\
   B_r &= \#\{i\in J:t_i\notin W_{r+1}\}.
\end{align*}
All three quantities depend on $Q$ and $\mathbf W$.
The term $A_r$ counts each requested transmission or transmission into a selected history once, unless the sender's history is already selected.
The set $J$ includes the requested sources and the local sources of the selected vertices.
We charge for each such source in each of the last $L$ stages, except when the sink is still selected at the end of that stage.
Thus the total cost is
\begin{equation}\label{eq:shannon-cost}
   F(Q,\mathbf W)=6c\sum_{r=0}^{3L-1} A_r+
                     \sum_{r=2L}^{3L-1} B_r .
\end{equation}

Call a decreasing sequence \emph{admissible} if $M(W_L)\le k/2$.
Define the unscaled rank $f$ and the desired rank $h$ by
\begin{equation}\label{eq:shannon-rank}
   f(Q)=\min\left\{Lk,\ \min_{\mathbf W\ \text{admissible}} F(Q,\mathbf W)\right\},
   \qquad h(Q)=\frac{f(Q)}{6c}.
\end{equation}
The inner minimum is over a finite set containing the all-empty sequence.
Without the mass restriction the constant sequence $W_r=V$ would give zero cost for every $Q$.
The union of two admissible sequences can violate the restriction, as can the addition of a single vertex to a prefix of one admissible sequence.
The cap $Lk$ lets us use both operations: every sequence obtained this way that violates the restriction already costs at least $Lk$.

\subsection{The cost of enlarging the selected sets}

\begin{lemma}\label{lem:shannon-cost}
For any $Q$ and any decreasing sequence $\mathbf W$ with $M(W_L)\le 3k/2$,
\begin{equation}\label{eq:shannon-middle}
   6c\sum_{r=L}^{2L-1} A_r+\sum_{r=2L}^{3L-1}B_r\ \ge\ L|J|.
\end{equation}
If also $M(W_L)>k/2$, then $F(Q,\mathbf W)\ge Lk$.
Consequently, for every decreasing sequence,
\begin{equation}\label{eq:shannon-compare}
   M(W_L)\le 3k/2\quad\Longrightarrow\quad f(Q)\le F(Q,\mathbf W).
\end{equation}
\end{lemma}

\begin{proof}
Call stage $r$ stable if $W_r=W_{r+1}$.
Each strict decrease removes at least one vertex permanently, so each block of $L$ stages contains at least $L-n\ge L/2$ stable stages.
At a stable stage $A_r$ counts the inward use of every edge crossing $W_r$.
Thus, writing $W^c=V\setminus W$, we have
\begin{equation}\label{eq:shannon-stable}
   c A_r\ge c|\delta(W_r)|\ge\min\{M(W_r),M(W_r^c)\}
   \qquad\text{at every stable stage}.
\end{equation}

In the middle block $L\le r<2L$ we have $M(W_r)\le 3k/2$.
Since the two sides have total mass $2k$, this gives $M(W_r)\le 3M(W_r^c)$.
Hence $3cA_r\ge M(W_r)\ge M(W_{2L})$ at each stable stage in this block.
Summing over at least $L/2$ such stages gives
\[
   6c\sum_{r=L}^{2L-1} A_r\ \ge\ L M(W_{2L}).
\]
In each of the last $L$ stages, every session in $J$ omitted from the count $B_r$ has its sink in $W_{r+1}\subseteq W_{2L}$.
There are at most $M(W_{2L})$ such sessions, even when several share a sink.
Adding $B_r\ge |J|-M(W_{2L})$ over this last block proves~\eqref{eq:shannon-middle}.

Now suppose $M(W_L)>k/2$.
Throughout the first block $0\le r<L$ we have $M(W_r)>k/2$, so $M(W_r^c)\le 3M(W_r)$.
By~\eqref{eq:shannon-stable}, each stable stage in this block satisfies
$3cA_r\ge M(W_r^c)\ge M(W_0^c)$.
It follows that
\[
   6c\sum_{r=0}^{L-1} A_r\ \ge\ L M(W_0^c).
\]
Every session outside $J$ has its source in $W_0^c$, whence $|J|+M(W_0^c)\ge k$.
Adding the first block to~\eqref{eq:shannon-middle} proves $F(Q,\mathbf W)\ge Lk$.
The comparison~\eqref{eq:shannon-compare} now follows from the minimum in~\eqref{eq:shannon-rank} for admissible sequences and from the cap for the others.
\end{proof}

\subsection{The polymatroid and its source ranks}

The costs are nonnegative and nondecreasing in $Q$ for each fixed $\mathbf W$, so $f$ and $h$ have both properties.
For $D\subseteq I$ take $Q=\{X_i:i\in D\}$.
Every admissible sequence costs at least $L|D|$ by~\eqref{eq:shannon-middle}, since $D\subseteq J$.
The all-empty sequence costs exactly $L|D|$, and $Lk\ge L|D|$.
Therefore
\[
   h(\{X_i:i\in D\})=\frac{L}{6c}|D|.
\]
This proves independence and, with $D=\varnothing$, normalization.
For $Q=\{Z_{r,a}\}$ the all-empty sequence costs $6c$, so each transmission has rank at most one.

To prove submodularity, first vary both $Q$ and $\mathbf W$.
Each summand in the counts $A_r$ and $B_r$ is a function of three membership bits of the form
\[
   \ind[(x\lor y)\land\neg z] = \max\{x,y,z\}-z .
\]
The maximum is the indicator that at least one of the three positions is selected.
It is submodular: if both sets hit these positions the sum on their union and intersection is at most two, and otherwise it equals the original sum.
Subtracting a single coordinate preserves submodularity.
Thus $F$ is jointly submodular, with the operations on sequences taken pointwise:
\begin{equation}\label{eq:shannon-joint}
   F(Q\cap Q',\mathbf W\cap\mathbf W')
       +F(Q\cup Q',\mathbf W\cup\mathbf W')
   \ \le\ F(Q,\mathbf W)+F(Q',\mathbf W').
\end{equation}

If $f(Q)=Lk$, then $f(Q\cup Q')\le f(Q)$ by the cap and $f(Q\cap Q')\le f(Q')$ by monotonicity.
The same argument applies if $f(Q')=Lk$.
Otherwise take admissible sequences $\mathbf W,\mathbf W'$ attaining $f(Q),f(Q')$.
Their intersection is admissible and their union is decreasing with
\[
   M(W_L\cup W'_L)\le M(W_L)+M(W'_L)\le k.
\]
We can therefore bound $f(Q\cup Q')$ by the union cost using~\eqref{eq:shannon-compare}, even if the union is inadmissible.
Bounding $f(Q\cap Q')$ by the intersection cost and applying~\eqref{eq:shannon-joint} gives
\[
    f(Q\cap Q')+f(Q\cup Q')\le f(Q)+f(Q').
\]
The positive rescaling in~\eqref{eq:shannon-rank} gives the same inequality for $h$.

\subsection{Causality and decoding}

For $0\le r\le 3L$, the view of vertex $v$ after the first $2r$ rounds is
\[
    P(v,2r)=\{X_i:s_i=v\}\cup
       \{Z_{p,a}:0\le p<r,\ \operatorname{head}(a)=v\}.
\]
At $r=3L$ this is its final view.
Fix $Q=P(v,2r)$ and an admissible sequence $\mathbf W$.
Add $v$ through time $r$ by setting
\[
   \widetilde W_p=
     \begin{cases}
        W_p\cup\{v\},&0\le p\le r,\\
        W_p,&r<p\le 3L.
     \end{cases}
\]
The new sequence is decreasing.
Since $s_i\ne t_i$, each session contributes at most one endpoint at $v$.
Hence $M(\widetilde W_L)\le k/2+k=3k/2$, so~\eqref{eq:shannon-compare} applies to the new sequence for \emph{every} query.

For the original $Q$, this change cannot increase any of the counts in~\eqref{eq:shannon-cost}.
Indeed, adding $v$ to $W_0$ leaves $J$ unchanged because $Q$ contains all sources at $v$, and enlarging later sets can only decrease $B_p$.
For $A_p$, enlarging the sender set $W_p$ can only remove charges.
Enlarging the receiver set $W_{p+1}$ can create a charge only for a transmission into $v$ with $p+1\le r$.
Each such transmission is already in $Q$, so the disjunction defining $A_p$ was already true.

We can now include one more variable $z$ without increasing the cost:
\begin{itemize}
   \item For a transmission $z=Z_{r,a}$ with tail $v$ and $r<3L$, the sender belongs to $\widetilde W_r$.
   The extra variable therefore contributes nothing to $A_r$.
   \item For decoding, take $r=3L$, $v=t_i$ and $z=X_i$.
   Even if $i$ enters $J$ for the first time, it contributes to none of the $B_p$, since $t_i\in\widetilde W_{p+1}$ throughout the last block.
\end{itemize}
In either case we obtain
\[
   f(Q\cup\{z\})\le F(Q\cup\{z\},\widetilde{\mathbf W})
                  \le F(Q,\mathbf W).
\]
This holds for every admissible $\mathbf W$, and $f(Q\cup\{z\})\le Lk$ as well.
Taking the minimum gives $f(Q\cup\{z\})\le f(Q)$, with equality by monotonicity.
This proves decoding.
It also shows that each transmission has zero conditional rank given the sender's view at the start of its stage.
For the second round the actual view $P(v,2r+1)$ contains $P(v,2r)$.
Submodularity and monotonicity imply for any $Q'\supseteq Q$ that
\[
    0\le h(Q'\cup\{z\})-h(Q')\le h(Q\cup\{z\})-h(Q)=0.
\]
Thus strict causality holds for the actual round schedule.
This verifies all the constraints of the relaxation, at rate $(L/(6c))/(6L)=1/(36c)$, proving Proposition~\ref{prop:shannon-expansion}.

\paragraph{Application to the Cayley networks.}
For $N=N(2,m,4000)$ with $m\ge1$, Lemma~\ref{lem:cayley-net} gives $\Phi(N)=1$ and~\eqref{eq:shannon-expansion} with $c=1$.
For every integer $j$ with $6j\ge 2n$, set $L=6j$.
The rank just constructed has $\ell=j$ on the alternating schedule of $36j$ rounds.
This proves the relaxation assertion of Theorem~\ref{thm:shannon}: $S(N)\ge 1/36$.
Thus, unlike on the grid, these constraints alone cannot force the rate to tend to zero as $m$ grows.
We have not realized the ranks as joint entropies, so this gives no achievability claim for general nonlinear coding.
The bound on $C_2(N)$ in Theorem~\ref{thm:shannon} uses an additional property of affine transmissions.

\section{A logarithmic gap in fixed characteristic}\label{sec:affine}

An affine protocol imposes relations between the symbols sent in different executions of the same schedule.
We use these relations to test the protocol on a family of inputs indexed by vectors in $K^3$.
Each source contributes $m$ independently chosen words to the family.
To distinguish all choices of these words, we record just one symbol per private midpoint per round across the entire family of executions.

\subsection{A counting bound from correlated inputs}

\begin{lemma}\label{lem:prime-cost}
For every prime $q$ and positive integers $m,b$, every vector-affine protocol in characteristic $q$ on $N(q,m,b)$ satisfies
\[
    m\ell\le 12bT,
    \qquad\text{and hence}\qquad
    m C_q\bigl(N(q,m,b)\bigr)\le 12b.
\]
\end{lemma}

\begin{proof}
Fix a protocol with alphabet $\mathcal A$, a nonzero finite-dimensional vector space over $\F_q$.
Keep the notation $K,\alpha,\Gamma,\Sigma,a$ of Section~\ref{sec:cayley}.
In the power basis $1,\alpha,\ldots,\alpha^{2m-1}$ of $K$ over $\F_q$, let $\lambda_j:K\to\F_q$ extract the coefficient of $\alpha^{m+j}$ for $0\le j<m$.
Define
\[
    L=\operatorname{span}_{\F_q}\{1,\alpha,\ldots,\alpha^{m-1}\},
    \qquad U_x=xL^3\subseteq K^3 \quad (x\in\Gamma).
\]
Assign the subspace $U_x$ to the core vertex $x$, its source leaf $x^-$, and all private midpoints $z_{x,g,r}$ with $g\in\Sigma$ and $1\le r\le b$.

\emph{Test inputs.}
Choose an arbitrary array $Z=(Z_{x,j})_{x\in\Gamma,\,0\le j<m}$ of words in $\mathcal A^\ell$.
For each $v\in K^3$, run the protocol with source input $X^Z(v)$ whose word at $x^-$ is
\begin{equation}\label{eq:affine-test}
    X^Z_x(v)=\sum_{j=0}^{m-1}\lambda_j\bigl((x^{-1}v)_1\bigr)\,Z_{x,j}.
\end{equation}
This input depends $\F_q$-linearly on $v$.
At the source, $X^Z_x(v)=0$ for every $v\in U_x$, since the first coordinate of $x^{-1}v$ lies in $L$.
At the destination $xa$, the assigned subspace contains the vectors
\[
    v_{x,j}=xa(\alpha^j e_1),\qquad 0\le j<m,
\]
where $e_1,e_2,e_3$ are the coordinate vectors in $K^3$.
Since $(x^{-1}v_{x,j})_1=\alpha^{m+j}$, we have
\begin{equation}\label{eq:affine-read}
    X^Z_x(v_{x,j})=Z_{x,j}.
\end{equation}
Thus each source sees only zeros in the runs indexed by its own subspace, whereas each destination must recover all $m$ of its requested words in the runs indexed by its subspace.

\emph{One extra direction.}
For $g=E_{ij}(c)$ with $c\in\{1,\alpha\}$ put $d_{x,g}=x(\alpha^m e_i)$.
The subspaces on opposite ends of the edge from a private midpoint to $xg$ satisfy
\begin{equation}\label{eq:affine-move}
    U_{xg}\subseteq U_x+\F_q d_{x,g},
    \qquad
    U_x\subseteq U_{xg}+\F_q d_{x,g}.
\end{equation}
Indeed, for $z\in L^3$ we have $g z=z+c z_j e_i$, with $c z_j\in L+\F_q\alpha^m$.
This proves the first inclusion after applying $x$.
For the second, apply $xg$ to $g^{-1}z=z-c z_j e_i$ and use $g e_i=e_i$.
In particular, the same extra direction suffices for either orientation of the transmission, including in odd characteristic.

\emph{Record and reconstruction.}
Write $Y_{t,e}(X)$ for the symbol sent on edge $e$ in round $t$ on input $X$.
For each triple $(x,g,r)$, take the edge $e$ between $z_{x,g,r}$ and $xg$.
In each round $t$, record just
\[
    Y_{t,e}\bigl(X^Z(d_{x,g})\bigr).
\]
We record nothing on the edges from $x$ to its assigned midpoints or to $x^-$.
We claim that the resulting map from arrays $Z$ to records is injective.

Suppose $Z$ and $Z'$ give the same record.
For any round and edge consider the difference
\[
    \Delta_{t,e}(v)=
    Y_{t,e}\bigl(X^Z(v)\bigr)-Y_{t,e}\bigl(X^{Z'}(v)\bigr).
\]
The two affine maps of $v$ have the same constant term $Y_{t,e}(0)$ by~\eqref{eq:affine-test}.
Hence $\Delta_{t,e}$ is linear over $\F_q$.
We show by induction on $t$ that $\Delta_{t,e}$ vanishes on the subspace assigned to the receiver of each transmission.

First take $v$ in the sender's subspace.
The sender's local source words agree in the two runs, since each is zero there.
By induction all symbols it received in earlier rounds agree at this $v$ as well.
Strict causality therefore gives $\Delta_{t,e}(v)=0$, including in the first round when the history is empty.
When both ends of $e$ have the same subspace, this proves the required assertion.
Otherwise $e$ is a recorded edge, and equality of the records gives $\Delta_{t,e}(d_{x,g})=0$.
Linearity and the appropriate inclusion in~\eqref{eq:affine-move} give vanishing on the receiver's subspace.
This completes the induction.

At $xa$ the two histories now agree for every $v\in U_{xa}$, and there is no local source.
In particular, zero-error decoding at $v_{x,j}$ gives $Z_{x,j}=Z'_{x,j}$ by~\eqref{eq:affine-read}.
This proves injectivity without any linearity assumption on the decoder.
Counting arrays and record positions gives
\[
    |\mathcal A|^{|\Gamma|m\ell}\le |\mathcal A|^{12|\Gamma|bT}.
\]
Since $|\mathcal A|>1$, cancellation gives the claimed inequality, and taking the supremum over protocols proves the capacity bound.
\end{proof}

For $N(2,m,4000)$, Lemma~\ref{lem:prime-cost} gives $C_2\le 48000/m$.
Together with $\Phi=1$ from Lemma~\ref{lem:cayley-net} and $S\ge 1/36$ from Section~\ref{sec:shannon}, this proves Theorem~\ref{thm:shannon}.
The affine restriction lets us extend equality from the sender's subspace and one extra direction to their linear span.
For unrestricted codes we have no such implication, so this comparison does not separate $S$ from $C$.

\subsection{Exact session counts and a choice of characteristic}

\begin{proof}[Proof of Theorem~\ref{thm:prime}]
For the upper bounds, the routing construction in Section~\ref{sec:model} works over $\F_q$ for every prime $q$.
In the fixed pipeline schedule, each occupied slot forwards a specified coordinate of a source word and each idle slot sends zero.
Both are linear functions of the source input.
The same approximation of fractional flows therefore gives $R\le C_q$, so by~\eqref{eq:flow-cut}, for $k\ge 2$ we have
\[
    \frac{\Phi}{C_q}\le \frac{\Phi}{R}\le \frac{80}{\log 2}\log k.
\]
Allowing a choice of characteristic can only increase the capacity.

\emph{One fixed prime.}
Use $b_q=4000q^2$ for odd primes and $b_2=4000$, as in Lemma~\ref{lem:expand}.
For $k\ge q^{32}$ let
\[
    m=\left\lfloor\frac{\log k}{16\log q}\right\rfloor.
\]
Then $m\ge 1$ and $q^{16m}\le k<q^{16(m+1)}\le q^{32m}$.
By Lemma~\ref{lem:cayley-net}, the network $N(q,m,b_q)$ has unit cut bound and $|\Gamma|\le q^{16m}$ sessions.
Apply Lemma~\ref{lem:pad} to obtain a network $N_{q,k}$ with exactly $k$ sessions and unit cut bound, without increasing $C_q$.
By Lemma~\ref{lem:prime-cost},
\begin{equation}\label{eq:affine-fixed}
    \frac{\Phi(N_{q,k})}{C_q(N_{q,k})}
    \ge \frac{m}{12b_q}
    \ge \frac{\log k}{c_q},
    \qquad c_q=384b_q\log q.
\end{equation}
This proves the lower bound on $D_q(k)$.

\emph{One network for all primes.}
The construction in~\eqref{eq:affine-fixed} depends on $q$.
To let the protocol choose the characteristic after seeing the network, fix the constants
\[
    \widehat c_q=\max\{4c_q,64\log q\}\qquad(q\text{ prime}).
\]
For each $k\ge 2^{64}$ we construct a single network $N_k$ with exactly $k$ sessions, $\Phi(N_k)=1$, and
\begin{equation}\label{eq:affine-common}
    \frac{\Phi(N_k)}{C_q(N_k)}\ge\frac{\log k}{\widehat c_q}
    \qquad\text{for every prime }q.
\end{equation}
Put $t=\lfloor\sqrt{k}\rfloor$ and let $P_t$ be the primes satisfying $q^{32}\le t$.
This set contains $2$ and has at most $t$ members.
Take one disjoint copy of $N_{q,t}$ for each $q\in P_t$.
Join these networks successively by bridges, then pad the resulting $t|P_t|\le t^2\le k$ sessions to exactly $k$.
By Lemma~\ref{lem:pad}, the cut bound stays equal to one, and projection to any component works for every characteristic.

If $q\in P_t$, project to $N_{q,t}$ and apply~\eqref{eq:affine-fixed} with $t$ in place of $k$.
This gives a ratio at least $\log t/c_q$, enough for~\eqref{eq:affine-common} since $k<(t+1)^2\le t^4$.
If $q\notin P_t$, then $t+1\le q^{32}$ and $k<q^{64}$.
In that case $\log k/\widehat c_q\le 1$, and the cut bound alone proves~\eqref{eq:affine-common}.

Finally, for a fixed nonempty finite set $P$ of primes, the capacity $C_P(N_k)=\max_{q\in P} C_q(N_k)$ equals one of these capacities.
Applying~\eqref{eq:affine-common} at a maximizing prime gives
\[
    D_P(k)\ge \frac{\Phi(N_k)}{C_P(N_k)}
    \ge \frac{\log k}{\max_{q\in P}\widehat c_q}.
\]
Thus we can take $c_P=\max_{q\in P}\widehat c_q$ without assuming that any finite protocol attains capacity.
\end{proof}

The constants in~\eqref{eq:affine-common} grow with $q$.
For primes outside $P_t$ we used only the cut bound, so the argument gives no improvement over $\Ca(N_k)\le 1$ when the choice of characteristic is unrestricted.

\section{One network for all finite fields}\label{sec:single}

A protocol may choose its field after seeing the entire network.
Recall from Section~\ref{sec:model} that
\begin{equation}\label{eq:single-fields}
  \Ca(N)=\sup_{q\ \mathrm{prime}} C_q(N).
\end{equation}
In fact, the achievable rate set is the union of the rate sets over prime fields.
Restriction of scalars to the prime field preserves affine transmissions without changing the alphabet, block length, or schedule.
Conversely, each prime field is itself eligible.
To bound this supremum we construct one component that works for all primes above a threshold.
We use the Cayley networks only for the remaining small primes.

\subsection{Charging the rank of a matrix difference}

In Lemma~\ref{lem:prime-cost} one extra test direction sufficed to compare the inputs at adjacent vertices.
Here we assign a matrix $A_v$ to each vertex $v$ and use its graph $\{(x,A_vx):x\in\F_q^m\}$ as the test subspace.
For fixed $x$, the test vectors at adjacent vertices differ only in the second coordinate.
The number of extra directions we need is the rank of the difference of their matrices.
Difference ranks also give prices for routing via the triangle inequality~\cite[\S5.3, proof of Theorem~3.2]{sort}.
An affine transmission may mix several sessions, so here we prove a bound directly on its dependence on the source words.

\begin{lemma}[Rank of differences]\label{lem:single-rank}
Let $q$ be prime and let $A_v\in\F_q^{m\times m}$ be arbitrary.
Write
\[
  D_i=A_{t_i}-A_{s_i},\qquad P_e=A_{v_e}-A_{u_e}.
\]
Every vector-affine protocol of characteristic $q$ satisfies
\begin{equation}\label{eq:single-rank}
  \ell\sum_{i\in I}\rk D_i\ \le\ T\sum_{e\in E}\rk P_e .
\end{equation}
The inequality also holds for networks with loops and parallel edges.
\end{lemma}

\begin{proof}
Work over $\F_q$ and let $\mathcal A$ be the vector alphabet.
Choose bases $\mathcal D_i$ of $\operatorname{im}D_i$ and $\mathcal P_e$ of $\operatorname{im}P_e$.
Independently assign a word $\theta_{i,w}\in\mathcal A^\ell$ to each $w\in\mathcal D_i$ for each $i$.
Extend the assignment for $i$ to a linear map $F_i^\theta:\F_q^m\to\mathcal A^\ell$, for instance by extending the basis and setting the remaining values to zero.
For $x,y\in\F_q^m$, use the full source input
\[
  X^\theta(x,y)_i=F_i^\theta(y-A_{s_i}x).
\]
Write $Y_{\tau,e}(X)$ for the actual symbol sent on edge $e$ in round $\tau$ on input $X$.
Record the following list for $\theta$:
\[
  \left(Y_{\tau,e}\bigl(X^\theta(0,w)\bigr):
                0\le\tau<T,\ e\in E,\ w\in\mathcal P_e\right).
\]
The list samples several executions of the protocol.
We claim that it determines the entire assignment.

Suppose $\theta$ and $\theta'$ give identical lists.
For each round and edge consider
\[
  \delta_{\tau e}(x,y)=
  Y_{\tau,e}\bigl(X^\theta(x,y)\bigr)
  -Y_{\tau,e}\bigl(X^{\theta'}(x,y)\bigr).
\]
This function is linear in $(x,y)$: both test inputs are linear, and the two copies of $Y_{\tau,e}(0)$ cancel.
Equality of the lists gives $\delta_{\tau e}(0,w)=0$ on $\mathcal P_e$, hence on $\operatorname{im}P_e$.
In particular,
\begin{equation}\label{eq:single-across}
  \delta_{\tau e}(x,A_{v_e}x)-\delta_{\tau e}(x,A_{u_e}x)
  =\delta_{\tau e}(0,P_e x)=0.
\end{equation}
This identity works in either scheduled direction.

Fix $x$ and compare, at each vertex $v$, the executions on $X^\theta(x,A_vx)$ and $X^{\theta'}(x,A_vx)$.
The pair of executions depends on $v$.
We prove by induction on the round that every received symbol agrees in the pair for its receiver.
For a transmission from $a$ to $b$, all local source words at $a$ vanish in the pair for $a$, and all earlier symbols received there agree by induction.
Strict causality gives equality of the current transmissions in the pair for $a$.
Equation~\eqref{eq:single-across} transfers this equality to the pair for $b$.
The induction starts with empty reception histories.

At $t_i$ the two local views therefore agree, so zero-error decoding gives
\[
  F_i^\theta(D_i x)=F_i^{\theta'}(D_i x).
\]
As $x$ varies, $D_i x$ attains every $w\in\mathcal D_i$.
This proves the claim without any linearity assumption on decoding.
There are $|\mathcal A|^{\ell\sum_i\rk D_i}$ assignments and at most $|\mathcal A|^{T\sum_e\rk P_e}$ lists.
Since $|\mathcal A|>1$, injectivity proves~\eqref{eq:single-rank}.
\end{proof}

\subsection{One component for all large characteristics}

For an integer $t\ge1$ put
\[
  b=2^t,\qquad d=2b-1,\qquad m=b^t=2^{t^2},\qquad s=2dt.
\]
We want matrix differences of bounded rank on average over supply edges and of rank $m$ on many demands.
The difficulty is to enforce the unit cut condition while keeping the number of sessions small.
The multivariate Hankel matrices in Lemma~\ref{lem:hankel-package} use only $d^t\le 2^t m$ entries of an integer array $w$ to specify an $m\times m$ matrix:
\[
  A(w)_{\alpha,\beta}=w_{\alpha+\beta},
  \qquad \alpha,\beta\in\{0,\ldots,b-1\}^t .
\]
The supply increments use $x\in\{1,\ldots,s\}^t$ and multipliers $a$ from a finite range of positive integers.
Their entries are $w_\gamma=a\prod_{h=1}^t x_h^{\gamma_h}$ for $\gamma\in\{0,\ldots,d-1\}^t$.
Then $A(w)$ is $a$ times the outer product of the monomial vector $(\prod_h x_h^{\alpha_h})_\alpha$ with itself, so its rank is at most one.
The target increment has a single nonzero entry $(s!)^{dt}$ at $(b-1,\ldots,b-1)$.
Its matrix is that scalar times a permutation matrix, which explains the condition $q>s$.
The factorial clears denominators in the interpolation argument for the cuts.
One can still interpolate the target from the supply monomials after deleting fewer than half of the sample tuples $x$.
This lets the cut comparison use a single constant independent of $t$.
The construction takes the arrays modulo a large integer to obtain a finite group.
If addition wraps around in some coordinate, the difference of the integer representatives can change.
The modulus is large enough that this happens with probability at most $1/(2m)$ at a uniform starting point for each increment.

\begin{lemma}\label{lem:single-large}
There is a network $L_t$ with $\Phi(L_t)=1$ and at most
$U_t=2^{2^{t^2+64t}}$ sessions such that
\[
  m C_q(L_t)\le 770 \qquad\text{for every prime }q>s.
\]
\end{lemma}

\begin{proof}
Take the finite abelian group $Z$, nonempty sample set $J$, translations $g_j,H$, and integer labels $A_z$ of Lemma~\ref{lem:hankel-package}.
Start with vertex set $Z$.
For each $(z,j,h)\in Z\times J\times\{1,\ldots,m\}$ put one session from $z$ to $z+H$ and $256$ undirected edges between $z$ and $z+g_j$.
Count all copies separately even when translations coincide.
Add one edge from $0$ to each $z\in Z$ for connectivity, allowing the loop at $0$.
The number of sessions is $p=|Z||J|m\le U_t$.

For a cut indicator $f:Z\to\{0,1\}$ write $\sigma_f(u)=\sum_{z\in Z}|f(z+u)-f(z)|$.
By~\eqref{eq:hankel-cut},
\[
  m|J|\sigma_f(H)\le 256m\sum_{j\in J}\sigma_f(g_j).
\]
The two sides count the separated sessions and the crossing supply edges before adding the star.
Apply Lemma~\ref{lem:split} to obtain $L_t$ with the same sessions and unit cut condition.
Isolating a terminal leaf gives $\Phi(L_t)=1$.
Every affine protocol on $L_t$ projects to the original network with the same external wire functions, so the projected protocol remains affine.

Fix any prime $q>s$ and reduce the integer labels modulo $q$.
By~\eqref{eq:hankel-ranks}, for each $j$ the mean of $\rk(A_{z+g_j}-A_z)$ over $z$ is at most $3/2$, and for at least half the $z$ the rank of $A_{z+H}-A_z$ is $m$.
Each star edge costs at most $m$.
Thus on the original network the two sums in Lemma~\ref{lem:single-rank} satisfy
\[
  \sum_i\rk D_i\ge \frac{pm}{2},\qquad
  \sum_e\rk P_e\le 256\cdot\frac32 p+|Z|m\le385p .
\]
The $m$ copies per sample ensure that the entire star costs at most $p$.
Since $p>0$, the projected protocol satisfies $m\ell/T\le770$.
Taking the supremum proves the lemma.
\end{proof}

\subsection{Small characteristics and the number of sessions}

If $q\le s$, the factorial in the target matrix vanishes modulo $q$.
We give each such prime a separate component.
The explicit dependence on $q$ in the Cayley construction lets us bound the total number of sessions.

\begin{lemma}\label{lem:single-uniform}
Let $t\ge1$ and $k\ge K_t=2^{2^{t^2+80t}}$.
There is a network $N$ with exactly $k$ sessions, $\Phi(N)=1$, and
\[
  m C_q(N)\le48000 \qquad\text{for every prime }q .
\]
\end{lemma}

\begin{proof}
For each prime $q\le s$ take the network
\[
  N_q=N(q,mq^2,4000q^2).
\]
Lemma~\ref{lem:expand} permits $4000q^2$ paths per ordered occurrence for every value of the second parameter.
By Lemmas~\ref{lem:cayley-net} and~\ref{lem:prime-cost}, $N_q$ is simple and connected, has cut bound one, and satisfies
\[
  mq^2 C_q(N_q)\le12\cdot4000q^2,\qquad
  m C_q(N_q)\le48000 .
\]
Increasing the extension degree from $2m$ to $2mq^2$ thus cancels the factor $q^2$ in the number of paths.
The session count is at most $q^{16mq^2}$.
Since $q\le s\le 2^{4t}$, we have
\[
  q^{16mq^2}\le 2^{64t\,2^{t^2+8t}}\le U_t,
\]
where the last inequality uses $64t\le2^{56t}$.

By Lemma~\ref{lem:pad}, pad $L_t$ and each $N_q$ to $U_t$ sessions, then join the components by bridges, without adding any sessions between components.
There are at most $s+1$ components, and
\[
  (s+1)U_t\le U_t^2=2^{2^{t^2+64t+1}}\le K_t .
\]
Pad the joined network to exactly $k$ sessions.
All these operations preserve simplicity, connectivity, and cut bound one.
They also allow projection to any original component in every characteristic.
In particular, the bridges cannot increase the attainable rate on a component: one fixes the other inputs to zero and simulates each attached network at its bridge endpoint.

Now let the protocol choose a finite field, of characteristic $q$.
For $q>s$ project to $L_t$ and apply Lemma~\ref{lem:single-large}; for $q\le s$ project to $N_q$.
Both cases give the claimed bound on $C_q(N)$ for the same $N$.
\end{proof}

\begin{proof}[Proof of Theorem~\ref{thm:single}]
Given $k\ge K_1$, take the largest integer $t\ge1$ with $K_t\le k$.
For the network of Lemma~\ref{lem:single-uniform}, equation~\eqref{eq:single-fields} gives $\Ca(N)\le48000/m$.
Since $K_t\le k<K_{t+1}$,
\[
  2^{t^2}\le\log k\le 2^{(t+1)^2+80(t+1)} .
\]
Here the lower bound uses $2^{80t}\log 2\ge1$.
It follows that $t\le2\sqrt{\log\log k}$, and, using $48000\le2^{16}$,
\[
  \frac{48000\log k}{m}
  \le 2^{82t+97}
  \le \exp\bigl(358\sqrt{\log\log k}\bigr).
\]
Thus for every such $k$,
\[
  \Da(k)\ \ge\ \frac{\Phi(N)}{\Ca(N)}
  \ \ge\ \frac{m}{48000}
  \ \ge\ \frac{\log k}{\exp\bigl(358\sqrt{\log\log k}\bigr)} .
\]
For each $\varepsilon>0$ the last expression is at least $(\log k)^{1-\varepsilon}$ once $\sqrt{\log\log k}\ge358/\varepsilon$.
Finally, $\Ca\ge C_2\ge R>0$ on every network, so~\eqref{eq:flow-cut} gives $\Da(k)\le D_2(k)\le80\log k/\log 2$.
\end{proof}

\section{Two sufficient conditions for a logarithmic gap}\label{sec:conditional}

Return to $N(2,m,4000)$, but now allow arbitrary nonlinear codes.
To bound their rate we need a price for each pair of vertices that applies to all protocols at once.
We give two sufficient conditions.
One concerns only the generator steps and the prescribed permutation on the core.
The other concerns expansion into a class of metric spaces and makes no reference to the network.
In both cases we use a flag of $m$ subspaces at each core vertex.
The flag will give a ratio of order $m$ between demand and supply distances where its largest subspace alone gives order $\sqrt m$.

\subsection{Which distances can charge a protocol?}

Call a symmetric nonnegative function $p$ on pairs of elements of a set $J$ a \emph{valid price} if it vanishes on the diagonal and, for every network and every $f:V\to J$,
\begin{equation}\label{eq:conditional-price}
 C(N)\sum_{i\in I}p(f(s_i),f(t_i))
 \ \le\ \sum_{e\in E}p(f(u_e),f(v_e)).
\end{equation}
The inequality uses prices themselves, even when it is convenient to estimate their squares.

For finite $J$, a tensor over a commutative semiring $\mathcal B$ has one finite index set per site $j\in J$.
A restriction applies a matrix $M_j$ at each site, sending an array $U$ to
\[
 U'(y)=\sum_z U(z)\prod_{j\in J} M_j(y_j,z_j).
\]
Products of tensors pair the indices at each site and multiply entries.
A \emph{spectral functional} $F$ assigns real values to all these tensors, is multiplicative for this product, satisfies $F(U')\le F(U)$ under restriction, and has value one on the scalar tensor $1$.
For $r\ge1$ let $W_r(u,v)$ be the equality wire with entry $\ind_{\{z_u=z_v\}}$ on $r$ labels per site.
Each site, including every $j\notin\{u,v\}$, has index set $\{1,\ldots,r\}$.
Only the entries at $u$ and $v$ are tested for equality.
All other indices are free: fixing them or repeating constant entries gives restrictions in both directions.
In particular $W_r(u,u)$ has value one.

\begin{lemma}[Wire prices]\label{lem:conditional-charge}
For every such $F$, the function $p_F(u,v)=\log F(W_2(u,v))$ is a valid price.
\end{lemma}

\begin{proof}
For fixed $u,v$, the value $g(r)=F(W_r(u,v))$ is nondecreasing by restricting labels and satisfies $g(rs)=g(r)g(s)$ by pairing labels.
Hence $g(r)\ge g(1)=1$.
Compare $r^h$ with the two successive powers of two bracketing it.
Taking logarithms, dividing by $h$ and letting $h\to\infty$ gives
$\log g(r)=p_F(u,v)\log r/\log 2$.

Merge vertices with the same $f$-label into a site, keeping all transmissions and requests, including those now local.
A site can run its original vertices separately.
For a protocol on alphabet $\mathcal A$ of size $r$, take one $W_r$ on the two sites of each edge in each round.
We claim that their product restricts to the product of $W_{r^\ell}$ on the pairs of session sites.

At each site index the columns by proposed records of all transmissions and the rows by one word per session.
A local $0/1$ matrix checks that nonincident transmission entries have a fixed dummy value, that every sent symbol agrees with the local source words and earlier receptions, and that each decoded word equals the corresponding row entry.
Unreachable local histories may be rejected.
Fix the rows at all sites, so in particular the source words are fixed.
The input wires identify the incident records at both ends.
Induction on rounds now forces exactly one record passing the sending checks: the actual run.
By zero-error decoding it passes the remaining checks exactly when both ends of each session have equal row entries.
Thus the restriction identity holds over any $\mathcal B$, with no multiplicity of accepting records.
The matrix acts on indices of records; the transmitted symbols need not be linear functions.

Apply $F$ and take logarithms.
The factor $\log r/\log 2$ cancels, leaving $\ell$ times the demand sum in~\eqref{eq:conditional-price} bounded by $T$ times the supply sum.
Taking the supremum of rates proves the lemma.
\end{proof}

\subsection{A price comparison on truncated flags}

Use $K=\F_{2^{2m}}$, its fixed multiplicative generator $\alpha$, and $\Gamma,\Sigma,a$ from Section~\ref{sec:cayley}.
All dimensions in this construction are binary.
For $1\le i\le m$, set
\[
 P_i=\operatorname{span}_{\F_2}\{1,\alpha,\ldots,\alpha^{i-1}\},
 \qquad U_i(x)=xP_i^3\le K^3 .
\]
Thus $U_m(x)$ is the test subspace of Section~\ref{sec:affine}.
For $i\le j$ let
\[
 h_{xy}(i,j)=\dim(U_i(x)+U_j(y))-\dim U_j(y).
\]
Define the following array, without assuming any realization by prices:
\begin{equation}\label{eq:conditional-flag}
 Q(x,y)=\sum_{i,j=1}^m
 \bigl(h_{xy}(\min(i,j),\max(i,j))+h_{yx}(\min(i,j),\max(i,j))\bigr).
\end{equation}
This use of a degree filtration is related to Tomar's weighted flags for function fields~\cite[\S6.1, Corollary~6.2]{tomar}.
Here we stop at degree $m-1$ and compare each $x$ with its own destination $xa$.

\begin{lemma}\label{lem:conditional-flag}
For every $x\in\Gamma$ and $g\in\Sigma$,
\[
 Q(x,xg)\le 2m,\qquad Q(x,xa)\ge m^3/4 .
\]
\end{lemma}

\begin{proof}
If $g=E_{uv}(c)$, then $U_i(xg)\subseteq U_i(x)+\F_2 x(\alpha^i e_u)$.
The extra vector belongs to $U_j(x)$ whenever $j>i$.
The reverse estimate follows from $g^2=1$.
Thus only the $m$ diagonal terms can contribute, each by at most two.

For the other inequality, apply $x^{-1}$ and read the coefficients of $\alpha^m,\ldots,\alpha^{m+i-1}$ in the first coordinate.
This map vanishes on $U_j(x)$ for every $j\le m$ and maps $U_i(xa)$ onto $\F_2^i$, by the power basis and $a_{11}=\alpha^m$.
Consequently $h_{xa,x}(i,j)\ge i$ for $i\le j\le m$.
Summing gives $Q(x,xa)\ge\sum_{i,j}\min(i,j)\ge m^{-1}(\sum_i i)^2\ge m^3/4$.
\end{proof}

\begin{definition}[A common functional on the orbit]\label{def:conditional-realizes}
For $A>0$, write $\operatorname{Realizes}(A)$ if for every $m\ge1$ there exist a commutative semiring, a spectral functional $F$ on the sites $\Gamma$ over this semiring and a scalar $\lambda>0$ such that
\begin{equation}\label{eq:conditional-test}
 p_F(x,xg)^2\le A^2\lambda Q(x,xg),\qquad
 p_F(x,xa)^2\ge \lambda Q(x,xa)
 \qquad(x\in\Gamma,\ g\in\Sigma).
\end{equation}
Only $A$ must be uniform in $m$.
\end{definition}

\subsection{A second condition: absence of ports}

For a field $\Bbbk$, a \emph{spectral point} is a spectral functional over $\Bbbk$ that is nonnegative, vanishes on zero tensors and is additive on direct sums (block sums with mixed entries zero).
Use the following class $\mathcal X_{\Bbbk}$ of targets from the finite-configuration formulation of spectral wire geometry~\cite{openaiMath}; compare~\cite[\S2]{eg}:
\begin{itemize}
\item $X$ is a complete metric space admitting a point at every fraction $t\in[0,1]$ between $x,y$, at distances $t d(x,y)$ and $(1-t)d(x,y)$ from them.
\item For every finite list $x_1,\ldots,x_s$ in $X$ there are a finite set $J$ of at least two sites, a spectral point $F$ on $J$ over $\Bbbk$, labels $w_i\in J$ and a number $\rho>0$ with $d(x_i,x_j)=\rho p_F(w_i,w_j)$ for all $i,j$.
The labels may repeat and there may be unused sites.
\end{itemize}
Using base-two wire logarithms instead only changes $\rho$.
Lemma~\ref{lem:conditional-charge} on the list of vertex images shows that the distance of each such target is a valid price.

\begin{definition}[Ports]\label{def:conditional-ports}
A field $\Bbbk$ \emph{has ports} if there are an integer $d_0\ge1$, a constant $\gamma>0$ and connected loopless $d_0$-regular undirected multigraphs of unbounded power-of-two order such that on every graph of the family,
\begin{equation}\label{eq:conditional-port}
 \E_{u,v} d(f(u),f(v))^2
 \ \le\ \gamma\,\E_{(u,v)\text{ arc}}d(f(u),f(v))^2
\end{equation}
for every $X\in\mathcal X_{\Bbbk}$ and every vertex map $f$ into $X$.
The first average uses independent uniform vertices.
The second counts both orientations of each edge with multiplicity.
\end{definition}

We use the graph conventions of the formal port condition in~\cite{openaiMath}, with the field left as a parameter; compare~\cite[Definition~11.1 and the normalization that follows]{eg}.
For a different use of the absence of ports to obtain simultaneous bounds on distances to sets of destinations, see Dong and Fan~\cite[\S2.3]{dongfan}.

\begin{theorem}[Conditional logarithmic gap]\label{thm:conditional}
For all $k\ge2^{36}$ the following implications hold:
\begin{align*}
 \text{Some field has no ports}\quad &\Longrightarrow\quad D(k)\ge \frac{\log k}{4608000},\\
 \operatorname{Realizes}(A),\quad A>0\quad &\Longrightarrow\quad D(k)\ge \frac{\log k}{4608000 A}.
\end{align*}
In either case $D(k)\le(80/\log 2)\log k$.
\end{theorem}

We prove neither premise and do not claim that they are equivalent.
The field $\Bbbk$ in the first premise need not be related to the binary indexing space or to the alphabet of any protocol.

\begin{remark}[Relation to Weak \#ETH]\label{rem:weak-eth}
The variable-count form of Weak \#ETH states that no fixed $\eta>0$ admits a deterministic algorithm counting the satisfying assignments of every $v$-variable, size-$s$ $3$-CNF formula in time $2^{O(v^{1-\eta})}\operatorname{poly}(s)$.
Proposition~2.2 of Dong and Fan~\cite{dongfan} states that if characteristic zero has ports (in the sense of regular symmetric multigraphs of unbounded order and bounded degree), then such a deterministic counting algorithm exists.
Because the connected loopless $d_0$-regular undirected multigraphs of unbounded power-of-two order in Definition~\ref{def:conditional-ports} are a special case of that graph class, and the port condition of~\cite{dongfan} may be tested on complete geodesic spectral spaces~\cite[Theorem~4.3]{eg}, which belong to $\mathcal X_{\Bbbk}$, failing the broader port condition implies failing Definition~\ref{def:conditional-ports} over characteristic zero.
Combining Proposition~2.2 of~\cite{dongfan} with Theorem~\ref{thm:conditional} therefore yields $D(k)\ge(\log k)/4608000$ for all $k\ge2^{36}$ under variable-count Weak \#ETH, matching the $(80/\log 2)\log k$ upper bound and giving $D(k)=\Theta(\log k)$.
Note that Proposition~2.2 of~\cite{dongfan} relies on external unrefereed preprints cited there; we have neither independently verified those upstream proofs nor formalized Weak \#ETH or Proposition~2.2 in Lean~4.
Our Lean~4 formalization starts from the explicit premises of Theorem~\ref{thm:conditional}.
\end{remark}

\paragraph{The common network calculation.}
It suffices for each $m$ to have a valid price $p$ on $\Gamma$ satisfying~\eqref{eq:conditional-test} in place of $p_F$.
By Lemma~\ref{lem:conditional-flag}, $p(x,xa)>0$ and
\[
 m p(x,xg)\le \sqrt{8}\,A p(x,xa)\le 3A p(x,xa).
\]
Give $x^-$ and each $z_{x,g,r}$ the label $x$.
Each path for $(x,g)$ costs $p(x,xg)$ and every leaf edge costs zero.
With $b=4000$ and $N=N(2,m,b)$ we get
\[
 m C(N)\sum_x p(x,xa)\le b m\sum_x\sum_{g\in\Sigma}p(x,xg)
 \le 36b A\sum_x p(x,xa).
\]
For $k\ge 2^{36}$ take $m=\lfloor(\log_2 k)/16\rfloor$.
Then $m\ge1$, $2^{16m}\le k$ and $\log k\le32m$.
Lemmas~\ref{lem:expand} and~\ref{lem:cayley-net} give $\Phi(N)=1$ and at most $k$ sessions.
Lemma~\ref{lem:pad} raises the count to $k$ without increasing capacity or changing the cut bound.
Thus $D(k)\ge m/(36b A)\ge(\log k)/(4608000 A)$.
This proves the second implication by Lemma~\ref{lem:conditional-charge}; the upper bound follows from~\eqref{eq:flow-cut}.
We next construct a valid price with $A=1$ under the first premise.

\subsection{From absence of ports to subspace distances}

We use two results from spectral geometry, stating their hypotheses to separate them from the open condition in Theorem~\ref{thm:conditional}.
First, every $X\in\mathcal X_{\Bbbk}$ satisfies the CAT(0) comparison~\cite[Theorem~4.3, equation~(4.4)]{eg}: for $t\in[0,1]$ there is $[x,y]_t$ satisfying, for every $z$,
\begin{equation}\label{eq:conditional-cn}
 d(z,[x,y]_t)^2
 \le (1-t)d(z,x)^2+t d(z,y)^2-t(1-t)d(x,y)^2.
\end{equation}
Taking $z=x,y$ and using the triangle inequality gives the two endpoint distances, and taking $z$ to be any other point with those distances proves uniqueness.
For this step the proof package retains the statement of \lean{hasCATZeroSegments_of_realizable} from~\cite{openaiMath}.

For $M\ge2$, let $\mathcal G_M$ be the set of $M$-planes in $\F_2^{2M}$.
For a placement in a metric space let $B_r$ be the mean squared distance over ordered pairs $U,W$ of type $r=M-\dim(U\cap W)$.
Proposition~11.2 of~\cite{eg} assumes that a finite field has a largest spectral flat dimension.
Its proof excludes the corners of a Euclidean cube and thereby obtains a uniform strict gap $B_M\le\beta B_1$ with $\beta<M$ for a sufficiently large power of two $M$~\cite[Lemma~11.3]{eg}.

\paragraph{Expansion from a strict gap.}
Our second input is the subsequent construction of graphs from such a gap~\cite[\S\S11.1.2--11.1.3]{eg}.
This step requires no cube exclusion.
In the formulation used here, suppose a class of complete metric spaces satisfying~\eqref{eq:conditional-cn} admits an integer $M\ge2$ and a constant $0\le\beta<M$ such that $B_M\le\beta B_1$ for every placement of $\mathcal G_M$ in any space of the class.
Then a single family of graphs as in Definition~\ref{def:conditional-ports} satisfies~\eqref{eq:conditional-port} for the whole class.
The transition probability from $u$ to $v$ is the arc multiplicity divided by the common degree, giving precisely the arc average in~\eqref{eq:conditional-port}.

The original Lean theorem \lean{expanders_of_grassmann_gap} in~\cite{openaiMath} assumes \lean{CATZero} for each target.
Its proof uses this hypothesis only to derive \lean{HasCATZeroSegments}, the comparison~\eqref{eq:conditional-cn}.
Our adaptation in \lean{GrassmannExpanders.lean} keeps the theorem name and conclusion, but assumes completeness and the comparison directly.

The strict inequality is what matters in this construction.
A random linear map from $\F_2^{2M}$ to $\F_2^s$ labels a plane by its values on a fixed basis.
Complementary planes have independent uniform labels; for adjacent planes the labels are independent within paired fibers conditional on the values on the intersection.
Write $\beta_0=\max\{1,\beta\}$ and $\theta=(\beta_0+M)/2$.
The strict gap permits $\varepsilon>0$ with $\beta_0(1+\varepsilon)<\theta<M$.
The one-step estimate \lean{bound_matchedKernel} in \lean{MatchedFiberKernel.lean} takes a Poincar\'e constant $\gamma$ to the bound $\beta_0((1+\varepsilon)\gamma+1+1/\varepsilon)$.
Taking $C_0\ge1$ with $C_0(\theta-\beta_0(1+\varepsilon))\ge\beta_0(1+1/\varepsilon)$ absorbs the additive term at every step.
This gives a symmetric stochastic matrix on $(2^s)^{M^j}$ points with at most $K_0^j2^s$ nonzeros per row and Poincar\'e constant at most $C_0\theta^j$, where $K_0,C_0$ depend only on $M,\beta$.
The recursion is \lean{sparse_kernels_of_matched_partitions} in \lean{GrassmannKernelRecursion.lean}, where $\alpha,C,K$ stand for $\theta,C_0,K_0$, respectively.
The bounded-degree amplification in the cited result uses a walk length of order $M^j$, so the coefficient of the previous Poincar\'e constant is $O((\theta/M)^j)$.
One fixes $j$ sufficiently large and then $s$ sufficiently large before iterating.

\begin{lemma}[Subspaces of all dimensions]\label{lem:conditional-subspaces}
If some field has no ports, then for every finite-dimensional binary space $H$ there is a metric space $Y$ satisfying~\eqref{eq:conditional-cn}, whose distance is a valid price, with points $y_U$ for all $U\le H$ such that
\begin{equation}\label{eq:conditional-subspace}
 d(y_U,y_W)^2=\delta(U,W):=\dim U+\dim W-2\dim(U\cap W).
\end{equation}
\end{lemma}

\begin{proof}
Fix a field $\Bbbk$ without ports and $M>\dim H$, $M\ge2$.
We recall the equality argument of~\cite[\S11.1.1]{eg}.
For points in cyclic order $a,b,c,d$, the sum of the squared diagonals is at most the sum of the squared sides.
Indeed, apply~\eqref{eq:conditional-cn} at the midpoint $o$ of $ac$ with $z=b,d$, and use
$d(b,d)^2\le 2d(b,o)^2+2d(d,o)^2$.
At equality $o$ is also the midpoint of $bd$, and comparison is sharp on either diagonal for both other corners.
Thus at each corner the two incident squared lengths sum to half the sum of the squared diagonals, so opposite sides have equal lengths.

Take independent summands $Z,R_0,R_1,S_0,S_1$ of dimensions $M-r-s,r,r,s,s$ with $r+s\le M$.
The four planes $Z+R_i+S_j$ form a quadrilateral with sides of types $r,s$ and diagonals of type $r+s$.
Average over uniform invertible changes of coordinates, which are transitive on pairs of any given type.
This gives $B_{r+s}\le B_r+B_s$, hence $B_r\le rB_1$.

The strict-gap implication applied to $\mathcal X_{\Bbbk}$ now gives placements with $B_1>0$ and $B_M/B_1\to M$, since $B_1=0$ forces $B_M=0$.
The targets can vary.
Rescale to $B_1=1$; the bounds $B_r\le r$ bound every distance because the set of planes is finite.
Pass to a subsequence on which the distance tables converge.
To keep interpolation points as well, take a closed ball of a common radius about one marked point in each rescaled target, containing all marked points.
On sequences in these balls take the limit of distances along a fixed nonprincipal ultrafilter and identify sequences at distance zero.
The result is a metric space $Y$.
Coordinatewise interpolants stay in the balls by~\eqref{eq:conditional-cn}, and the same inequality passes to the limit.
So does~\eqref{eq:conditional-price}: represent the finitely many vertex images by sequences and take the limit of the two finite sums.
This proves validity without needing a spectral point for the limit.

In $Y$ the marked planes have $B_1=1$ and $B_M=M$.
Since $M\le B_r+B_{M-r}\le M$, each $B_r=r$.
Every quadrilateral above attains equality because its nonnegative deficit averages to zero.
For clarity we explain why, for $0<r<M$, this determines \emph{each} type-$r$ pair.
Write its planes as the spans of two disjoint lists of $r$ private columns together with the same $M-r$ common columns, the combined list being independent.
Replacing a common column by one outside the entire span preserves the distance by equality of opposite sides in a quadrilateral of types $(r,1)$.
Such changes connect all choices of common columns with the private ones fixed.
Indeed, to insert a missing target column inside the span, exchange it for a nontarget column with nonzero coefficient, going first through a column outside the span.
One exists since $M+r<2M$.
A target column already outside can be inserted directly.
The same exchange argument works for ordered lists, since two positions can be swapped through a spare outside column.

Next replace a private column $v$ by $v'$ outside the span of all private columns.
Choose common columns including $v+v'$, possible since $M-r\ge1$.
Neither plane changes in this representation.
By the same connectivity argument on the $2r$ private columns, the squared distance is constant on the type and hence equals $r$.
We need no pointwise conclusion for $r=M$.

Finally put $h=\dim H$ and let $\dim Z=M-h$.
In $H\oplus H^*\oplus Z\oplus Z$ use the $M$-plane
$U\oplus U^\circ\oplus Z\oplus0$, where $U^\circ$ is the annihilator of $U$.
Since $U^\circ\cap W^\circ=(U+W)^\circ$, the type of the two images is $\delta(U,W)\le h<M$.
Type zero is immediate, so the marked points of these planes give~\eqref{eq:conditional-subspace}.
\end{proof}

\subsection{Averaging a flag in one target}

Consider first the assignment $x\mapsto y_{U_m(x)}$ in Lemma~\ref{lem:conditional-subspaces}.
For each generator $E_{uv}(\alpha)$ the squared distance is two: the extra direction in Lemma~\ref{lem:conditional-flag} occurs by applying the generator to $\alpha^{m-1}e_v$.
The other six steps cost zero.
The squared distance to $xa$ lies between $2m$ and $6m$ by the same coefficient test and $\dim U_m(x)=3m$.
To improve the resulting square-root ratio, we average the entire truncated flag.

For a basis of $H$, its coordinate subspaces have squared distances equal to the sizes of symmetric differences by~\eqref{eq:conditional-subspace}.
These are the corner distances of a Euclidean unit cube.
We give the interpolation argument~\cite[\S4.4]{eg} because it is important that averages defined using different bases agree.

\begin{lemma}[Cube interpolation]\label{lem:conditional-cube}
In a metric space satisfying~\eqref{eq:conditional-cn}, an isometric copy of the corners of a Euclidean unit cube extends to an isometric copy of the cube.
\end{lemma}

\begin{proof}
We first verify the rectangle calculation.
Let $a,b,c,d$ have the six distances of a Euclidean rectangle in cyclic order, with squared sides $L,W,L,W$.
For $P_s=[a,b]_s$, $Q_t=[d,c]_t$, we claim
$d(P_s,Q_t)^2=W+L(s-t)^2$.
Along any segment $[u,v]_t$ the function $d(z,[u,v]_t)^2-t^2d(u,v)^2$ is convex by~\eqref{eq:conditional-cn} on subsegments and uniqueness.
Equality in comparison at the midpoint therefore gives equality on the entire segment.

In particular, by quadrilateral equality, $q=[a,c]_t$ satisfies
$d(b,q)^2=(1-t)^2 L+t^2 W$.
The triangle inequality through $P_s$ and a weighted square bound give
\[
 s\,d(b,q)^2\le s(1-s)L+d(P_s,q)^2 .
\]
Indeed $s((1-s)\sqrt L+u)^2\le s(1-s)L+u^2$ for $u\ge0$.
Use~\eqref{eq:conditional-cn} on $ac$ to bound the last squared distance above.
After cancellation and division by $t>0$ we obtain
\[
 d(P_s,c)^2\ge (1-s)^2L+W-t(1-s)(L+W).
\]
Let $t$ decrease to zero; comparison on $ab$ gives the reverse bound at the limit.
By symmetry all distances from a side point to the opposite corners have their Euclidean values.
For the midpoints $P_{1/2},Q_{1/2}$ the quadrilateral inequality on $a,P_{1/2},Q_{1/2},d$ now gives squared distance at least $W$, and comparison gives at most $W$.
Propagate midpoint equality first along $dc$ with $P_{1/2}$ fixed, then along $ab$ with $Q_t$ fixed, proving the claim.
To fill a cube, allow its coordinates to vary in $[0,1]$ one at a time.
Any two segments in the new coordinate have the six endpoint distances of such a rectangle, with $L=1$ and $W$ the squared distance in the other coordinates.
Thus interpolation preserves all distances at each step.
\end{proof}

\begin{proof}[Completion of the proof of Theorem~\ref{thm:conditional}]
Apply Lemma~\ref{lem:conditional-subspaces} to $H=K^3$ of binary dimension $6m$.
For each $x$, start at $y_{U_1(x)}$ and for $j=2,\ldots,m$ interpolate from the current point toward $y_{U_j(x)}$ at fraction $1/j$.
Denote the result by $z_x$.
This definition uses only the ordered flag.

To compute $d(z_x,z_y)$, choose a basis adapted to the two flags $U_i=U_i(x)$ and $W_i=U_i(y)$.
Such a basis exists: append $H$ to both flags and start each with zero.
In each $U_i\cap W_j$ choose a basis of a complement to
$(U_{i-1}\cap W_j)+(U_i\cap W_{j-1})$.
By induction on $i+j$ the chosen vectors up to $(i,j)$ form a basis of the intersection, since the two preceding rectangles of indices overlap in a basis of $U_{i-1}\cap W_{j-1}$.

Inside the cube for this basis, the interpolants are ordinary arithmetic means by uniqueness of segments.
Polarizing the squared distance between these means gives
\[
 2m^2 d(z_x,z_y)^2
 =\sum_{i,j=1}^m\bigl(
 \delta(U_i,W_j)+\delta(W_i,U_j)-\delta(U_i,U_j)-\delta(W_i,W_j)\bigr).
\]
For $i\le j$, nesting and the dimension formula reduce the summand to $2(h_{xy}(i,j)+h_{yx}(i,j))$; for $j<i$ interchange the indices.
Thus $m^2 d(z_x,z_y)^2=Q(x,y)$.
Although the basis may depend on the pair, every $z_x$ lies in the same space $Y$ and is independent of that choice.
Its distance pulled back to $\Gamma$ is a valid price satisfying~\eqref{eq:conditional-test} with $A=1$ and $\lambda=m^{-2}$.
The common network calculation proves the first implication.
\end{proof}

\section{Formal verification}\label{sec:formal}

The accompanying Lean~4 development starts with finite types for vertices, undirected edge positions and sessions.
In particular, the upper bounds on coding apply to a \emph{supremum} over alphabets, message lengths and fixed schedules.
No converse assumes a protocol attaining that supremum.
The instance predicate is \lean{Gap.Frontier.Inst.Admissible}; the underlying protocol structure is \lean{Gap.Cut.Protocol}.
The flow--cut comparison uses the proof library of~\cite{cao}.
The formal argument that fractional routing is achievable uses explicit schedules for rounded path flows.

\begin{table}[htbp]
\centering
\caption{\textbf{Where to check the quantifiers.} The upper block uses the namespace \lean{WidthGap}. The lower block also uses the separate geometry development, with namespace \lean{CutSupplement}.}
\label{tab:formal}
\small
\begin{tabularx}{\linewidth}{@{}l>{\raggedright\arraybackslash}X@{}}
\toprule
Claim & Selected Lean declarations \\
\midrule
Theorem~\ref{thm:main} & \lean{Article.main_bound}, \lean{Paper.general}, \lean{Paper.divergence}, \lean{Paper.unbounded} \\
Transcript convention & \lean{Transcript.compare}, \lean{Transcript.sparsity_eq_cut}, \lean{Transcript.sandwich} \\
Theorem~\ref{thm:width} & \lean{Article.width_suprema}, \lean{AnyHistory.rate_width}, \lean{Transcript.unit_bound} \\
Theorem~\ref{thm:shannon} & \lean{Article.shannon_of_data}, \lean{AnyHistory.bounds}, \lean{History.all_history} \\
Theorem~\ref{thm:prime} & \lean{Article.prime_tight}, \lean{Prime.simultaneous}, \lean{Prime.finite_tight} \\
Theorem~\ref{thm:single} & \lean{Article.field_supremum}, \lean{Single.field_rates_eq}, \lean{Single.joined}, \lean{Single.sandwich}, \lean{Single.near_log} \\
Flag price criterion & \lean{FlagOrbit.conditional} \\
\midrule
Theorem~\ref{thm:conditional} & \lean{geometry_of_no_port}, \lean{logarithmic}, \lean{conditional_gap} \\
\bottomrule
\end{tabularx}
\end{table}

The declarations \lean{Paper.same_grid} and \lean{Single.joined}, both listed in \lean{proof-index.tsv}, address different uniformity issues.
The former uses one instance for the symbol, transcript entropy and Shannon bounds.
The latter constructs the network before quantifying over the characteristic.
For the Shannon relaxation, \lean{AnyHistory.Full} permits any fixed schedule; the more specialized \lean{History.Full} is used to exhibit a feasible alternating one.
The two implications of Theorem~\ref{thm:conditional} have different premises.
The declaration \lean{FlagOrbit.conditional} assumes \lean{FlagOrbit.Realizes} at a positive constant.
The declaration \lean{CutSupplement.conditional_gap} assumes that some field fails \lean{CutSupplement.Port}.
The unconditional bounds of Theorems~\ref{thm:main}--\ref{thm:single} use neither assumption.

\par\noindent\begin{minipage}{\linewidth}
The Lean~4 repository is hosted at:
\begin{center}\small
\href{https://github.com/cao-artifacts/network-coding-cut-lean4}{\nolinkurl{github.com/cao-artifacts/network-coding-cut-lean4}}
\end{center}
\end{minipage}\par\medskip
The file \lean{proof-index.tsv} in the proof package lists the Lean declarations for each numbered theorem, proposition, lemma and corollary; \lean{declarations.log} gives their types and axiom dependencies.
In the \lean{conditional} directory the files with prefix \lean{Article} collect unconditional statements in the form used here.
See also \lean{LinkResults.lean} for Corollary~\ref{cor:grid-unit} and Lemmas~\ref{lem:shannon-cost}, \ref{lem:single-large} and~\ref{lem:conditional-subspaces}, and \lean{Cube.lean} for Lemma~\ref{lem:conditional-cube}.
Of these five statements, only Lemma~\ref{lem:conditional-subspaces} assumes the absence of ports.
Use Lean~4.36.0 with Mathlib at commit \lean{fc4f59e577feb1a4956671bc04ac18aaaf8cd842}.
After installing the pinned dependencies as described in the archive, run \lean{./verify} in \lean{paper/lean} and then in \lean{conditional}.
The first command rebuilds the network library and checks the imported declarations.
The second checks the core build, compiles the remaining arguments, and replays the combined declarations in a fresh kernel environment over Mathlib.
Each audit inspects all imported project modules, not its own entry file. Replay includes the entry file and counts each declaration name only once.
The permitted axioms are \lean{propext}, \lean{Classical.choice} and \lean{Quot.sound}.
A theorem with an explicit hypothesis can pass this test without establishing its hypothesis.

The geometric development adapts portions of the OpenAI mathematics library~\cite{openaiMath}, including Grassmannian rigidity, nonlinear expansion and spectral wire geometry.
It also uses the relevant finite identities from Khoruzhii's formalization~\cite{fock}.
The package records the source revisions and modifications.
The checks apply to the stated formal models and theorems; they do not establish equivalence with other coding conventions beyond the comparisons proved here.

\section*{Use of AI tools}
The construction and the proofs in this paper were developed with assistance from large language models (ChatGPT and Claude). The author has checked all contents of the paper.

\appendix
\section{A uniform expansion estimate}\label{sec:expansion}

We prove Lemma~\ref{lem:expand} for the twelve generators of Section~\ref{sec:cayley}.
We follow the approach via relative property~$(T)$ and bounded generation used by Shalom and by Kassabov and Nikolov~\cite{shalom,kn}.
We give the finite sums and constants explicitly, since the network uses only the listed generators and its number of paths depends on the expansion estimate.

Fix a cut $U\subseteq\Gamma=\SL_3(K)$, put $f=\ind_U$, and write
\[
  \Delta(g)=\sum_{x\in\Gamma}|f(x)-f(xg)|^2,
  \qquad B=B(U)=\sum_{g\in\Sigma}\Delta(g).
\]
Each summand in $\Delta(g)$ is the indicator that $(x,g)$ crosses the cut.
In particular, $B$ has no contribution from an extra list of inverses.
We will prove
\begin{equation}\label{eq:expansion-elementary}
  \Delta(E_{ij}(t))\le 200\kappa B
  \qquad(i\ne j,\ t\in K),
\end{equation}
where $\kappa=q^2$ works for every prime $q$, and $\kappa=1$ also works for $q=2$.
The point of~\eqref{eq:expansion-elementary} is that $t$ can be arbitrary even though $\Sigma$ uses just $1$ and $\alpha$.
Ten row additions will then suffice to bound $\Delta(g)$ for every $g\in\Gamma$.

\subsection{Two commuting coordinates}

Fix $i\ne j$ and let $r$ be the remaining index.
For $y=(y_1,y_2)\in A=K^2$ and $t\in K$, define
\[
  V(y)=E_{ij}(y_1)E_{rj}(y_2),\qquad
  S_t=E_{ir}(t),\qquad T_t=E_{ri}(t).
\]
The two off-diagonal entries in $V$ lie in the same column, so
$V(y)V(z)=V(y+z)$.
The six matrices $V(1,0),V(0,1),S_1,T_1,S_\alpha,T_\alpha$ belong to $\Sigma$.
We will use the two translations $V(1,0),V(0,1)$ to bound the mass of certain frequencies, and the other four matrices to move frequencies into sets of controlled mass.

Choose an $\F_q$-linear map $L:K\to\F_q$ with $L(1)=1$ by extending $1$ to a basis.
With $\zeta$ a primitive complex $q$th root of unity, put $\chi(u)=\zeta^{L(u)}$, reading the exponent modulo $q$.
This additive character has two useful properties.
First, for every $u\ne0$, some integer $h\ge0$ satisfies $\chi(\alpha^h u)\ne1$:
one can take $\alpha^h=u^{-1}$ since $\alpha$ generates $K^\times$ and $\chi(1)=\zeta\ne1$.
Second,
\begin{equation}\label{eq:expansion-cost}
  \chi(u)\ne1\quad\Longrightarrow\quad
  1\le\kappa |1-\chi(u)|^2 .
\end{equation}
Indeed, if $\omega=\chi(u)\ne1$, then $\sum_{h=0}^{q-1}\omega^h=0$ and
$|1-\omega^h|\le h|1-\omega|$ by telescoping.
Thus
\[
  1=\left|\frac1q\sum_{h=0}^{q-1}(1-\omega^h)\right|
    \le q|1-\omega|.
\]
Squaring proves~\eqref{eq:expansion-cost} for $\kappa=q^2$.
When $q=2$, the only possible nontrivial value is $-1$, so $\kappa=1$ suffices.

For a function $h:\Gamma\to\mathbb C$ use the normalized Fourier transform
\[
  \widehat h(x,p)=\frac{1}{|A|}\sum_{y\in A}\chi(p\cdot y)\,h(xV(y)),
  \qquad p\cdot y=p_1y_1+p_2y_2,\quad p\in A .
\]
The normalization gives
\begin{equation}\label{eq:expansion-parseval}
  \sum_{x\in\Gamma}\sum_{p\in A}|\widehat h(x,p)|^2
  =\frac{1}{|A|}\sum_{x\in\Gamma}\sum_{y\in A}|h(xV(y))|^2
  =\sum_{x\in\Gamma}|h(x)|^2 .
\end{equation}
For the first equality, expanding the square gives an inner sum
$\sum_p\chi(p\cdot(y-z))$.
If $y\ne z$, choose $v$ with $v\cdot(y-z)=1$.
Shifting $p$ by $v$ multiplies the sum by $\chi(1)\ne1$ without changing it, so it vanishes.
If $y=z$, it equals $|A|$.
The second equality uses that $x\mapsto xV(y)$ is a permutation for each $y$.

\subsection{The action of the six generators on frequencies}

Write $F=\widehat f$ and define the mass of $P\subseteq A$ by
\[
   w(p)=\sum_{x\in\Gamma}|F(x,p)|^2,\qquad
   \mu(P)=\sum_{p\in P}w(p).
\]
For $g\in\Gamma$ let $R_g f(x)=f(xg)$.
Changing variables from $y$ to $y+z$ in the transform gives
$\widehat{R_{V(z)} f}(x,p)=\chi(-p\cdot z)F(x,p)$.
Apply~\eqref{eq:expansion-parseval} to $f-R_{V(z)} f$ to get
\begin{equation}\label{eq:expansion-translation}
   \Delta(V(z))
    =\sum_{p\in A}|1-\chi(-p\cdot z)|^2w(p)
    \le 4\mu(A\setminus\{0\}).
\end{equation}
Conversely, for the two unit translations, \eqref{eq:expansion-cost} bounds the mass of
$D_s=\{p\in A:\chi(p_s)\ne1\}$, $s=1,2$.
Since $\chi(-u)=\overline{\chi(u)}$, we obtain
\begin{equation}\label{eq:expansion-exception}
   \mu(D_1)\le\kappa\Delta(V(1,0))\le\kappa B,\qquad
   \mu(D_2)\le\kappa\Delta(V(0,1))\le\kappa B .
\end{equation}

For the four remaining generators, multiplication of elementary matrices gives
\[
  V(y) S_t=S_t V(y_1-t y_2,y_2),\qquad
  V(y) T_t=T_t V(y_1,y_2-t y_1).
\]
The corresponding changes of frequency are
\[
  \sigma_t(p)=(p_1,p_2+t p_1),\qquad
  \tau_t(p)=(p_1+t p_2,p_2).
\]
In fact, $\sigma_t(p)\cdot(y_1-t y_2,y_2)=p\cdot y$, and likewise
$\tau_t(p)\cdot(y_1,y_2-t y_1)=p\cdot y$.
Thus for $(g,\rho)=(S_t,\sigma_t)$ or $(T_t,\tau_t)$, changing the summation variable in the transform gives
\[
  \widehat{R_g f}(x,p)=F(xg,\rho(p)).
\]
In particular the frequency shears have a plus sign even in odd characteristic.
For $t\in\{1,\alpha\}$, \eqref{eq:expansion-parseval} now yields
\[
  \sum_{x,p}|F(x,p)-F(xg,\rho(p))|^2=\Delta(g)\le B .
\]
If $\rho(P)\subseteq Q$, it follows that
\begin{equation}\label{eq:expansion-transfer}
  \mu(P)\le \tfrac43\mu(Q)+4 B.
\end{equation}
Indeed, $|u|^2\le\tfrac43|v|^2+4|u-v|^2$ by the triangle inequality and
$2|v||u-v|\le |v|^2/3+3|u-v|^2$.
Apply this with $u=F(x,p)$, $v=F(xg,\rho(p))$ and sum over $\Gamma\times P$.
The map $(x,p)\mapsto(xg,\rho(p))$ is injective into $\Gamma\times Q$, and the sum of squared differences is at most its sum over all frequencies.

\subsection{The first nontrivial character value}

It remains to control nonzero frequencies outside $D_1\cup D_2$.
For each nonzero $p$ let $d=d(p)$ be the first index $h\ge0$ at which
\[
  (a_h,b_h)=\bigl(\chi(\alpha^h p_1),\chi(\alpha^h p_2)\bigr)
\]
differs from $(1,1)$.
The choice of $\alpha$ and $\chi$ guarantees that $d$ exists.
Partition $A\setminus\{0\}$ into the three sets
\[
\begin{array}{c|ccc}
 & \mathcal X & \mathcal Y & \mathcal Z\\ \hline
 a_d & \ne1 & =1 & \ne1\\
 b_d & =1 & \ne1 & \ne1
\end{array}
\]
and denote their masses by $X,Y,Z$, respectively.
The four frequency shears give the inclusions
\begin{equation}\label{eq:expansion-inclusions}
\begin{aligned}
  \sigma_1(\mathcal X)&\subseteq\mathcal Z,
  &\tau_1(\mathcal Y)&\subseteq\mathcal Z,\\
  \sigma_\alpha\bigl((\mathcal X\cup\mathcal Z)\setminus D_1\bigr)
       &\subseteq\mathcal Y,
  &\tau_\alpha\bigl((\mathcal Y\cup\mathcal Z)\setminus D_2\bigr)
       &\subseteq\mathcal X .
\end{aligned}
\end{equation}
For the first inclusion, $\sigma_1$ changes $(a_h,b_h)$ to $(a_h,b_h a_h)$.
For $p\in\mathcal X$ this leaves all earlier pairs trivial and gives $(a_d,a_d)$ at $d$.
For the first inclusion in the second row, $\sigma_\alpha$ instead gives $(a_h,b_h a_{h+1})$.
Here $a_d\ne1$, and the exclusion of $D_1$ ensures $d\ge1$.
The new pairs are trivial for $h<d-1$, and the pair at $d-1$ is $(1,a_d)$, as required.
Interchanging the coordinates proves the two inclusions for $\tau$.

The second row of~\eqref{eq:expansion-inclusions} moves the first nontrivial value one index earlier.
We use each inclusion only once, on a whole set of frequencies, to avoid a loss depending on the possible indices $d$.
Put $H=\kappa B\ge B$.
By~\eqref{eq:expansion-transfer}, adding back at most $H$ for each excluded set by~\eqref{eq:expansion-exception}, we have
\[
\begin{aligned}
 X&\le\tfrac43 Z+4H,   & Y&\le\tfrac43 Z+4H,\\
 X+Z&\le\tfrac43 Y+5H, & Y+Z&\le\tfrac43 X+5H .
\end{aligned}
\]
Adding within each row gives
\[
  X+Y\le\tfrac83 Z+8H,\qquad 2Z\le\tfrac13(X+Y)+10H .
\]
Substituting the first inequality into the second gives $Z\le(57/5)H$, and hence $X+Y\le(192/5)H$.
Thus
\[
  \mu(A\setminus\{0\})=X+Y+Z\le 50\kappa B.
\]
Taking $z=(t,0)$ in~\eqref{eq:expansion-translation} proves~\eqref{eq:expansion-elementary}.

\subsection{Ten row additions and averaging}

Every matrix $M\in\SL_3(K)$ reduces to the identity by at most ten additions of a multiple of one row to another.
To see this without using row scalings or swaps, consider the columns in order.

\begin{enumerate}
\item In column one, find a nonzero entry $M_{s1}$ below the diagonal.
If both entries vanish, then $M_{11}\ne0$ by invertibility, so add row one to row two and take $s=2$.
Using the current entries, add $(1-M_{11})/M_{s1}$ times row $s$ to row one.
The pivot is now $1$, and two more additions clear the entries below it.
This takes at most four additions.
\item The lower right $2\times2$ block now has determinant $1$.
If $M_{32}=0$, then $M_{22}\ne0$; add row two to row three in that case.
Add $(1-M_{22})/M_{32}$ times the current row three to row two, then clear the other two entries of column two using row two.
These at most four additions preserve column one.
\item The first two columns are now the first two columns of the identity.
The determinant forces $M_{33}=1$, so two additions of multiples of row three finish the reduction.
\end{enumerate}

Each addition is left multiplication by an elementary matrix, whose inverse is elementary with the coefficient negated.
Consequently every $g\in\Gamma$ is a product of at most ten matrices covered by~\eqref{eq:expansion-elementary}.
For a cut indicator the squared difference is also the absolute difference.
Comparing $f(x),f(xg),f(xgh)$ and summing over $x$ therefore gives
$\Delta(gh)\le\Delta(g)+\Delta(h)$, since $x\mapsto xg$ permutes $\Gamma$.
We conclude that $\Delta(g)\le 2000\kappa B$ for all $g$.

For fixed $x$, the vertex $xg$ runs through $\Gamma$ exactly once as $g$ varies.
Hence
\[
  \min\{|U|,|\Gamma\setminus U|\}
   \le \frac{2|U|\,|\Gamma\setminus U|}{|\Gamma|}
   =\frac1{|\Gamma|}\sum_{g\in\Gamma}\Delta(g)
   \le 2000\kappa B .
\]
Multiplying by two proves~\eqref{eq:cayley-expand} with $b=4000q^2$ for all primes, or with $b=4000$ in characteristic two.

\section{The integer Hankel construction}\label{sec:hankel}

The large-characteristic component of Section~\ref{sec:single} uses the same translations and integer matrices for every prime above a threshold.
The target must cross each cut at most a constant times as often as an average supply translation.
Yet the target must change the matrix label by full rank at many sites, while each supply translation changes it by bounded rank on average.
Arranging monomials in a Hankel matrix gives the rank comparison.
To keep the cut comparison independent of the number of variables, we interpolate on a set of full tuples selected separately for each Fourier character.

\begin{lemma}[Hankel translations]\label{lem:hankel-package}
Let $t\ge 1$ be an integer and set
\[
 b=2^t,\qquad d=2b-1,\qquad m=b^t=2^{t^2},\qquad s=2dt.
\]
There are a finite abelian group $Z$, a nonempty finite index set $J$, supply increments $(g_j)_{j\in J}$ in $Z$, a target increment $H\in Z$, and labels $A_z\in\Z^{m\times m}$ for $z\in Z$ with the following properties.
For every coloring $f:Z\to\{0,1\}$,
\begin{equation}\label{eq:hankel-cut}
 \sum_{z\in Z}|f(z+H)-f(z)|
 \le 256\,\E_{j\in J}\sum_{z\in Z}|f(z+g_j)-f(z)|.
\end{equation}
Over every field of prime characteristic $q>s$, the images of the labels satisfy
\begin{equation}\label{eq:hankel-ranks}
 \E_{z\in Z}\rk(A_{z+g_j}-A_z)\le \frac32\quad(j\in J),
 \qquad
 \Pr_{z\in Z}\bigl[\rk(A_{z+H}-A_z)=m\bigr]\ge\frac12.
\end{equation}
All averages and probabilities are uniform on the indicated sets.
The parameters satisfy
\begin{equation}\label{eq:hankel-size}
 s\le 2^{4t},\qquad |Z|\,|J|\,m\le 2^{2^{t^2+64t}}.
\end{equation}
\end{lemma}

\begin{proof}
Write $[h]=\{1,\ldots,h\}$ for positive integers $h$.
We index exponents and matrix entries starting at zero:
\[
 \mathcal I=\{0,\ldots,d-1\}^t,\qquad
 \mathcal P=\{0,\ldots,b-1\}^t,\qquad n_0=|\mathcal I|=d^t.
\]
For $w\in\Z^{\mathcal I}$ define the integer matrix $A(w)$ by
\[
 A(w)_{\alpha,\beta}=w_{\alpha+\beta}
 \qquad(\alpha,\beta\in\mathcal P).
\]
The sum in the subscript is coordinatewise over the integers: its largest possible entry is $2b-2=d-1$.
In particular, $A$ is additive on integer arrays.

\medskip\noindent
\textbf{Two types of increments.}
We use $L$ to clear the interpolation denominators, $K$ to bound the sum of absolute coefficients in one variable, and $M$ for the corresponding bound in $t$ variables:
\[
 L=(s!)^d,\qquad K=dL(s+1)^d,\qquad M=K^t.
\]
For $y\in[s]$ put $v(y)=(1,y,\ldots,y^{d-1})$ and let $u=L e_{b-1}$, where $e_{b-1}$ is the coordinate vector for exponent $b-1$.
For $x\in[s]^t$ define
\[
 V_x=v(x_1)\otimes\cdots\otimes v(x_t),\qquad U=u^{\otimes t}.
\]
Our integer supply increments are $aV_x$ for $(x,a)\in J=[s]^t\times[M]$, and the target increment is $U$.
Thus $(V_x)_\gamma=\prod_{\nu=1}^t x_\nu^{\gamma_\nu}$, whereas $U$ has a single nonzero entry $L^t$ at $(b-1,\ldots,b-1)$.
If $p_x$ is the restriction of $V_x$ to $\mathcal P$, then
\[
 A(aV_x)=a\,p_x p_x^{\mathsf T},\qquad
 A(U)_{\alpha,\beta}
    =L^t\ind_{\{\beta=(b-1,\ldots,b-1)-\alpha\}}.
\]
The first identity follows by adding exponents.
The second matrix is $L^t$ times a permutation matrix, since coordinatewise reversal is a bijection of $\mathcal P$.
After mapping the entries into a field, the supply matrices therefore have rank at most one, and the target has rank $m$ whenever $s!$ is nonzero.
The scalar $a$ preserves the rank bound and will allow us to control cuts despite the large interpolation coefficients.

\medskip\noindent
\textbf{Passing to a finite group.}
Take
\[
 B=M(s+1)^{dt}+(s!)^{dt},\qquad Q=2mn_0 B\,s!+1,\qquad
 Z=(\Z/Q\Z)^{\mathcal I}.
\]
Let $\pi_Q:\Z^{\mathcal I}\to Z$ be reduction modulo $Q$, and let $\widetilde z$ denote the lift of $z\in Z$ with entries in $\{0,\ldots,Q-1\}$.
Define
\[
 g_{(x,a)}=\pi_Q(aV_x),\qquad H=\pi_Q(U),\qquad A_z=A(\widetilde z).
\]
Only the translations use addition modulo $Q$.
To evaluate ranks we map the integer entries of the labels directly into the field, so we need no relation between $Q$ and the characteristic.

For any one of the integer increments $w=aV_x$ or $w=U$, each entry lies between $0$ and $B<Q$.
Indeed, each of the $t$ factors in an entry of $V_x$ is at most $(s+1)^d$, and $L^t=(s!)^{dt}$.
For a uniform $z$, coordinate $\gamma$ wraps around under addition of $w$ precisely when $\widetilde z_\gamma\ge Q-w_\gamma$.
There are $w_\gamma$ such residues, so a union bound gives
\[
 \Pr_z\bigl[\widetilde{z+\pi_Q(w)}-\widetilde z\ne w\bigr]
 \le \sum_{\gamma\in\mathcal I}\frac{w_\gamma}{Q}
 \le \frac{n_0 B}{Q}\le\frac{1}{2m}.
\]
Outside this event $A_{z+\pi_Q(w)}-A_z=A(w)$, and on the event the rank is at most $m$.
For each fixed supply index the mean rank is thus at most $1+m/(2m)=3/2$.
If $q>s$, then $s!$ is nonzero in the field, and the target difference has full rank with probability at least $1-1/(2m)\ge 1/2$.
This proves~\eqref{eq:hankel-ranks}.

\medskip\noindent
\textbf{Interpolation after deletions.}
To compare cuts we first express $U$ as an integer combination of a prescribed subset of the $V_x$.
The subset will depend on a character of $Z$, so it need not be a Cartesian product.
We claim that whenever $S\subseteq[s]^t$ omits fewer than $(s-d+1)^t$ points, there are integers $c_x$ such that
\begin{equation}\label{eq:hankel-interp}
 U=\sum_{x\in S} c_x V_x,\qquad \sum_{x\in S}|c_x|\le M.
\end{equation}

First take any set $T\subseteq[s]$ of $d$ distinct nodes.
For $y\in T$ write
\[
 \ell_y(X)=\prod_{\substack{r\in T\\r\ne y}}\frac{X-r}{y-r},
 \qquad \lambda_y=L[X^{b-1}]\ell_y(X),
\]
where $[X^i]$ denotes coefficient extraction.
For $0\le i<d$, the polynomials $X^i$ and $\sum_{y\in T}y^i\ell_y(X)$ agree on $T$ and both have degree less than $d$.
Taking their coefficients of degree $b-1$ and multiplying by $L$ yields
\[
 \sum_{y\in T}\lambda_y y^i=L\ind_{\{i=b-1\}},
 \qquad\text{hence}\qquad
 u=\sum_{y\in T}\lambda_y v(y).
\]
Each $y-r$ divides $s!$, so the product of the $d-1$ denominators divides $L$ and every $\lambda_y$ is an integer.
The sum of absolute coefficients of the numerator is at most $\prod_{r\in T\setminus\{y\}}(1+r)\le(s+1)^{d-1}$ by expansion.
Since each denominator has absolute value at least one, $\sum_{y\in T}|\lambda_y|\le dL(s+1)^d=K$.

Now fix $s,d$ and induct on the number $h$ of coordinates, with deletion threshold $\rho^h$ for $\rho=s-d+1$ and coefficient bound $K^h$.
For $h=1$ fewer than $\rho$ deletions leave at least $d$ nodes.
For $h>1$ let $S\subseteq[s]^h$ omit fewer than $\rho^h$ tuples.
Call a first coordinate $y$ good if its section $S_y=\{x':(y,x')\in S\}$ omits fewer than $\rho^{h-1}$ points of $[s]^{h-1}$.
There are fewer than $\rho$ bad first coordinates because their missing points are disjoint and the total is less than $\rho^h$.
Choose $d$ good first coordinates for $T$.
In the identity
\[
 u^{\otimes h}=\sum_{y\in T}\lambda_y v(y)\otimes u^{\otimes(h-1)}
\]
expand the last factor separately for each $y$, using the induction hypothesis on $S_y$.
All resulting indices belong to $S$, and the sum of absolute coefficients is at most $\sum_{y\in T}|\lambda_y|K^{h-1}\le K^h$.
This proves~\eqref{eq:hankel-interp} for $h=t$.
Bernoulli's inequality and $s=2dt$ give
\[
 \frac{\rho^t}{s^t}=\left(1-\frac{d-1}{s}\right)^t
 \ge 1-\frac{t(d-1)}s\ge\frac12.
\]
Consequently, any set retaining more than half the tuples suffices.
Since the coefficients are integers, applying $\pi_Q$ gives the same relation in $Z$ without dividing modulo $Q$.

\medskip\noindent
\textbf{Amplifying a phase.}
For $|\zeta|=1$ and $0\le\varepsilon\le 1/4$ we use the implication
\begin{equation}\label{eq:hankel-phase}
 \frac1M\sum_{a=1}^M |1-\zeta^a|^2\le\varepsilon^2
 \quad\Longrightarrow\quad
 M|1-\zeta|\le 4\varepsilon.
\end{equation}
Indeed, Cauchy--Schwarz bounds $\sum_{a=1}^M|1-\zeta^a|$ by $M\varepsilon$.
Let $P=\sum_{a=1}^M\sum_{r=1}^a\zeta^r$.
Each power occurs at most $M$ times, so
\[
 \left|P-\frac{M(M+1)}2\right|
 \le M\sum_{r=1}^M|1-\zeta^r|\le M^2\varepsilon,
 \qquad |P|\ge M^2/4.
\]
On the other hand, telescoping each inner sum gives
$(1-\zeta)P=\zeta\sum_{a=1}^M(1-\zeta^a)$, whose modulus is at most $M\varepsilon$.
Combining the two bounds proves~\eqref{eq:hankel-phase}.

\medskip\noindent
\textbf{One selection of tuples per character.}
Fix a character $\chi$ of $Z$ with values in the complex unit circle.
Put $\zeta_x=\chi(\pi_Q(V_x))$, so $\chi(g_{(x,a)})=\zeta_x^a$, and set
\[
 e_x=\frac1M\sum_{a=1}^M |1-\zeta_x^a|^2,
 \qquad e=\frac1{s^t}\sum_{x\in[s]^t}e_x.
\]
We claim
\begin{equation}\label{eq:hankel-char}
 |1-\chi(H)|^2\le 256e=256\,\E_{j\in J}|1-\chi(g_j)|^2.
\end{equation}
If $e\ge 1/64$, the left side is at most $4\le 256e$.
Otherwise retain $S=\{x:e_x\le 4e\}$.
If $e=0$ every tuple remains; for $e>0$ at most one quarter are discarded by the mean bound.
For every retained tuple, \eqref{eq:hankel-phase} with $\varepsilon=2\sqrt e\le 1/4$ gives $|1-\zeta_x|\le 8\sqrt e/M$.
Apply~\eqref{eq:hankel-interp} to this $S$ and reduce modulo $Q$.
We get $\chi(H)=\prod_{x\in S}\zeta_x^{c_x}$.
On the unit circle, $|1-zw|\le |1-z|+|1-w|$ and $|1-z^{-1}|=|1-z|$, so negative coefficients are allowed in the estimate
\[
 |1-\chi(H)|\le \sum_{x\in S}|c_x|\,|1-\zeta_x|
 \le M\frac{8\sqrt e}{M}=8\sqrt e.
\]
Squaring gives the bound $64e$ in this case, proving~\eqref{eq:hankel-char}.
We selected the full tuples $x$ only once.
The factor $K^t$ from repeated interpolation cancels against the single factor $M$ from phase amplification, leaving a constant independent of $t$.

\medskip\noindent
\textbf{From characters to cuts.}
For a real function $f$ on $Z$ define $\widehat f(\chi)=\sum_{z\in Z}f(z)\chi(-z)$.
Use the characters $\chi_r(z)=\exp(2\pi\mathrm i\langle \widetilde r,\widetilde z\rangle/Q)$ indexed by $r\in Z$.
Summing the geometric series in each coordinate yields
$\sum_{r\in Z}\chi_r(y-z)=|Z|\ind_{\{y=z\}}$.
Expanding the squares therefore gives
\[
 \sum_{r\in Z}|\widehat f(\chi_r)|^2
 =\sum_{y,z\in Z} f(y) f(z)\sum_{r\in Z}\chi_r(y-z)
 = |Z|\sum_{z\in Z}|f(z)|^2.
\]
For a shift $w\in Z$, changing variables in the Fourier sum for $f(\,\cdot+w)-f$ multiplies $\widehat f(\chi_r)$ by $\chi_r(w)-1$.
Thus
\[
 \sum_{z\in Z}|f(z+w)-f(z)|^2
 =\frac1{|Z|}\sum_{r\in Z}|\widehat f(\chi_r)|^2\,|1-\chi_r(w)|^2.
\]
The weights are nonnegative and independent of $w$.
Summing~\eqref{eq:hankel-char} with these weights compares the squared differences for $H$ and $g_j$.
For a two-coloring each squared difference equals the absolute difference, which proves~\eqref{eq:hankel-cut}.

\medskip\noindent
\textbf{Size.}
Write $\mathcal T(r)=2^{2^r}$.
If two positive numbers are at most $\mathcal T(r)$ for $r\ge 0$, both their sum and their product are at most $\mathcal T(r+1)=\mathcal T(r)^2$.
Also $\mathcal T(r)^{2^h}=\mathcal T(r+h)$.
Since $t\le 2^t$ and $d\le 2^{t+1}\le 2^{2t}$, we have $s=2dt\le 2^{4t}$ and $dt\le 2^{3t}$.
It follows that $s!\le s^s\le\mathcal T(8t)$ and $s+1\le\mathcal T(5t)$.
Applying the power and product estimates gives
\[
 \begin{aligned}
  L=(s!)^d &\le\mathcal T(10t), & (s+1)^d &\le\mathcal T(7t),\\
  K=dL(s+1)^d &\le\mathcal T(12t), & M=K^t &\le\mathcal T(13t).
 \end{aligned}
\]
Similarly $(s+1)^{dt}\le\mathcal T(8t)$ and $(s!)^{dt}\le\mathcal T(11t)$, giving $B\le\mathcal T(15t)$.
Since $m=2^{t^2}$ and $n_0=d^t\le 2^{(t+1)t}$, we have
\[
  2mn_0\le 2^{2t^2+t+1}\le\mathcal T(4t),
  \qquad 2t^2+t+1\le 4t^2\le 2^{2t+2}\le 2^{4t}.
\]
It follows that $Q=2mn_0 B\,s!+1\le\mathcal T(18t)$.

In the exponent of $|Z|=Q^{n_0}$ we retain the bound $n_0\le 2^{t^2+t}$ to keep the coefficient of $t^2$ equal to one.
This gives $|Z|\le\mathcal T(t^2+19t)$.
Since $s^t\le\mathcal T(5t)$ and $Mm\le\mathcal T(14t)$, we have $|J|m=s^tMm\le\mathcal T(15t)$.
Multiplying gives $|Z|\,|J|\,m\le\mathcal T(t^2+19t+1)\le\mathcal T(t^2+64t)$, as required in~\eqref{eq:hankel-size}.
\end{proof}

\begingroup
\raggedright
\bibliographystyle{plain}
\bibliography{bib/references}
\endgroup
\end{document}